# Signal-to-Noise Ratios of observations necessary to constrain AMOC tipping thresholds

Amane Kubo[1], Manuel Santos Gutiérrez[2], Oliver R.A. Dunbar[3], Yohei Sawada[1]

[1]The University of Tokyo, [2]University of Leicester, [3]California Institute of Technology,

Correspondence to: Amane Kubo (amanetf0323@g.ecc.u-tokyo.ac.jp)

**Abstract**

Predicting irreversible state transitions remains one of the greatest challenges in climate science. When model-based prediction is adopted, uncertainty in model parameters can limit predictions of climate tipping. While sensitivity of stationary mean to model parameters generally increases as the system approaches to the bifurcation point, the variance of finite-time averages can also increase, potentially limiting the information available for inference. This study establishes a mathematical framework quantifying the information of finite-time temporal mean statistics by Signal-to-Noise Ratio (SNR) of selected observables in proximity to the Atlantic Meridional Overturning Circulation (AMOC) bifurcation point. Within a local linearized framework, we formulated a SNR for parameter estimation and a SNR for critical threshold estimation using spectra of Jacobian matrices and demonstrated through numerical experiments with a AMOC 5-box model that the SNRs for parameter estimation and critical threshold estimation are consistent with performances of parameter estimation and critical threshold estimation, respectively**.** We found that observables that project strongly onto the leading mode tended to rank higher for AMOC tipping-threshold estimation than for model parameter estimation. These results provide a dynamical basis for observation selection in tipping prediction, clarifying how response amplification and temporal variability jointly determine the predictive values of observations.

**Key points**

- We formulated a Signal-to-Noise Ratio (SNR) of an observable for climate tipping prediction to evaluate how the observable at a specific forcing parameter works for improving climate tipping prediction.
- We demonstrated that the SNR for climate tipping prediction is consistent with OSSE experiments using AMOC 5-box model.
- We found that Observables that project strongly onto the leading mode tended to rank higher for AMOC tipping-threshold estimation than for model parameter estimation.

# 1 Introduction

Climate tipping in the Earth system, exemplified by the collapse or significant weakening of the Atlantic Meridional Overturning Circulation (AMOC) (Stommel., 1961; Clark et al., 2002; van Westen et al., 2024) or the dieback of the Amazon rainforest (Cox et al., 2004；Bagniewski et al., 2023; Flores et al., 2024), underscores the imperative for robust tipping point prediction (Lenton et al., 2023). Climate tipping is a long-term stable state transition, so it may happen just because of noisy atmospheric processes. Therefore, predicting whether a climate tipping happens or not with a single trajectory is almost infeasible (Daron and Stainforth., 2013). Lohmann et al. (2024) suggested that the second type of predictability, how probable the climate tipping is, can be and is worth quantifying. Whether the risk of climate tipping is predictable or not is a major concern in the climate science community (Ben-Yami et al., 2024; Winkelmann et al., 2025) and it is a grand challenge to assess it using Earth System Models (ESMs) and observation data.

The tipping point embedded in ESM strongly depends on model parameters (Boot and Dijkstra., 2026; Yamazaki et al., 2024), and the parameters need to be calibrated using observation data. The informativeness of observation data for reliable tipping risk assessment depends on the choice of observation variables and observation periods, particularly on how far prior to the tipping point the observations are made. Kubo and Sawada. (2025) demonstrated that observation data closer to tipping point is more informative to the tipping prediction using idealized climate model. The assessment of the value of observations has been performed with ESMs. Practically ESM–observation integration experiments have adopted time-averaged climate statistics to evaluate the distance between simulations and observations (Fletcher et al., 2022; Kubo and Sawada., 2026). Dunbar et al. (2021) discussed the merits of learning from time-averaged climate statistics, including reducing the effects of chaotic variability and facilitating parameter uncertainty quantification by smoothing the cost function in parameter space. The averaging periods and selected observation variables differ from study to study. Williamson et al. (2017) used the 1960–1990 EN3 temperature and salinity climatology (Ingleby and Huddleston., 2007) to calibrate the global ocean model NEMO–ORCA2, while Chang et al. (2014) assimilated 1955–2006 data from World Ocean Atlas 2009 to calibrate UVic ESCM. However, few studies provide mathematical perspectives to know which kinds of variables are informative for future tipping prediction, or how the information of the observation for tipping prediction changes as the tipping point is approached.

Linear response theory (Kubo., 1957; Santos Gutiérrez and Lucarini., 2022), which provides a rigorous framework for quantifying the macroscopic response of a system to infinitesimal parameter perturbations using fluctuation in the equilibrium state, predicts that the macroscopic response diverges as the system approaches a bifurcation point. However, this theoretical expectation is often contradicted in practice, where estimates of the mean field exhibit increasing variance near tipping points, leading to a paradoxical deterioration in inference accuracy of mean field (Santos Gutiérrez et al., 2026). A stronger mean response near a bifurcation can coincide with greater sampling uncertainty in the estimated mean, and we need to quantify both effects on the inference accuracy.

In this study, we defined a Signal-to-Noise Ratio (SNR) for parameter estimation and tipping prediction, demonstrating that spectral properties of the system strongly influence how informative temporal mean of observables, based on the theory in Santos Gutiérrez et al. (2026) and numerical verification using AMOC 5-box model (Wood et al., 2019; Alkhayuon et al., 2019). We also demonstrated that the SNR for parameter estimation is consistent with the parameter identifiability but also found it is not consistent with estimation of critical threshold or tipping prediction. Then, we defined a SNR for critical threshold estimation and confirmed that the SNR is consistent with tipping prediction. Our results imply that the SNRs for parameter estimation and tipping prediction have a potential to be practical to estimate the performance of parameter identification and climate tipping prediction accuracy even without brute-force sensitivity tests and OSSE experiments.

## 2 Bayesian formulation of parameter estimation and saddle estimation problems

In this section, we derive SNR of observables for parameter estimation and tipping prediction. Assuming that we estimate posterior parameter distribution using temporal mean statistics, we define SNR of parameter estimation. $\boldsymbol{x} \in \mathbb{R}^n$ is state variable and we get observation of scalar observable $y = \boldsymbol{h}^T \boldsymbol{x}$**,** where $\boldsymbol{h} \in \mathbb{R}^n$ is an observation vector. In this setting, the SNR of temporal mean statistics of observable y for parameter estimation is a ratio of the sensitivity of the mean field to parameters to uncertainty of estimation of the mean field from limited observation. Here, we assume that parameter perturbation vector $\boldsymbol{\delta\theta}$ follows $\boldsymbol{\delta\theta} \sim N\left(0, C_{prior}\right)$, and the mean field of observable $\langle y \rangle$ is shifted by $\delta\langle y \rangle$ subject to the parameter perturbation. In addition, we assume that estimated variance of the mean field of $\langle y \rangle$ is $V_{\boldsymbol{h}}$, then we define the SNR of temporal mean statistics of observable y for parameter estimation as the following equation:

$$\rho_{\boldsymbol{h}} = \mathbb{E}\left[\frac{\delta\langle y \rangle^2}{V_{\boldsymbol{h}}}\right], \tag{1}$$

where $\mathbb{E}[\cdot]$ denotes the expectation taken with respect to the distribution of the parameter perturbation.

### 2.1 SNR for parameter estimation in Bayesian parameter estimation

In this subsection, we formulate a Bayesian parameter estimation problem using temporal mean statistics, then show that the SNR for parameter estimation is a good indicator of variance reduction by conditioning on the temporal mean statistics of observation. Consider an $n$-dimensional system $d\boldsymbol{x} = \boldsymbol{F}(\boldsymbol{x}, \theta, H)dt + \sigma d\boldsymbol{W}$. Linearizing around a stable steady-state $\boldsymbol{x}_0(\theta, H)$ subject to Gaussian noise yields a multidimensional OU process:

$$d\boldsymbol{x} = J\boldsymbol{x}dt + U\boldsymbol{\delta\theta}dt + \sigma d\boldsymbol{W}, \tag{2}$$

where $\boldsymbol{x} \in \mathbb{R}^n$ is state variable, $J := \nabla_{\boldsymbol{x}} \boldsymbol{F}(\boldsymbol{x}_0, \theta, H) \in \mathbb{R}^{n \times n}$ is Jacobian of the drift, $U := \partial \boldsymbol{F} / \partial \boldsymbol{\theta} \in \mathbb{R}^{n \times p}$ is sensitivity matrix of drift term to parameter $\boldsymbol{\theta} \in \mathbb{R}^p$ and $H$ is a forcing parameter. $\boldsymbol{\delta\theta}$ is a unit vector governing the direction of the parameter perturbation, and $\sigma \in \mathbb{R}$ defines the noise structure. In practical frameworks, we observe a scalar quantity $y = \boldsymbol{h}^T \boldsymbol{x}$ determined by an observation vector $\boldsymbol{h} \in \mathbb{R}^n$. For fixed $\theta$ and $H$, let $\mu_{\theta,H}^{on}$ denote the invariant measure of the stochastic dynamics linearized bout the stable AMOC on equilibrium. We define the stationary mean of the state variable $\langle \boldsymbol{x} \rangle$ and observable $\langle y \rangle$ as $\langle \boldsymbol{x} \rangle = \int \boldsymbol{x}\, \mu_{\theta,H}^{on}(dx)$ and $\langle y \rangle = \int \boldsymbol{h^T x}\, \mu_{\theta,H}^{on}(dx)$ and we estimate it from finite number of samples using sample mean.

The deterministic steady state shift by the parameter perturbation is $\delta\langle \boldsymbol{x} \rangle = -J^{-1}U\boldsymbol{\delta\theta}$, and the stationary mean of observable $\langle y \rangle$ is shifted as the following equation:

$$\delta\langle y \rangle = -\boldsymbol{h}^T J^{-1} U \boldsymbol{\delta\theta}. \tag{3}$$

This equation implies that we assume that the observable and parameters have a linear relationship. We formulated the uncertainty quantification of parameters using the observable y in the following way:

$$\delta\langle y \rangle = {\boldsymbol{s_h}}^T \boldsymbol{\delta\theta} \tag{\textbf{4}}$$

$$D_{\boldsymbol{h}} = {\boldsymbol{s_h}}^T \boldsymbol{\delta\theta} + \eta, \eta \sim N(0, V_{\boldsymbol{h}}) \tag{5}$$

$$\boldsymbol{\delta\theta} \sim N\left(0, C_{prior}\right) \tag{6}$$

where $D_{\boldsymbol{h}}$ is a sample mean from discrete scalar observation data to estimate $\langle y \rangle$, $\boldsymbol{s_h} = -(\boldsymbol{h}^T J^{-1} U)^T$, $\eta$ and $\boldsymbol{\delta\theta}$ are stochastic variables representing observation/estimation error and parameters to be estimated, respectively, and $C_{prior}$ is the covariance matrix of the parameter perturbation $\boldsymbol{\delta\theta}$. Then, we derived the likelihood and posterior distribution given $D_{\boldsymbol{h}}$:

$$D_h | \delta\theta \sim N({\boldsymbol{s_h}}^T \boldsymbol{\delta\theta}, V_h), \tag{7}$$

$$\boldsymbol{\delta\theta} | D_h \sim N\left( \frac{C_{prior} \boldsymbol{s_h} D_h}{{\boldsymbol{s_h}}^T C_{prior} \boldsymbol{s_h} + V_h}, C_{prior} - \frac{C_{prior} \boldsymbol{s_h} {\boldsymbol{s_h}}^T C_{prior}}{{\boldsymbol{s_h}}^T C_{prior} \boldsymbol{s_h} + V_h} \right), \tag{8}$$

where $V_{\boldsymbol{h}}$ is a noise of $D_{\boldsymbol{h}}$ coming from observation errors and estimator errors. Details of $V_{\boldsymbol{h}}$ are discussed in the section 2.2. How much $D_{\boldsymbol{h}}$ reduces the prior uncertainty of the parameters is an effective metric to evaluate the impacts of the observation, so we derived the posterior gain $\Delta_{\boldsymbol{\theta}}$ as the following equation:

$$\Delta_{\boldsymbol{\theta}} = tr\left[\left(C_{prior} - C_{post}\right){C_{prior}}^{-1}\right] = \frac{\rho_{\boldsymbol{h}}}{1 + \rho_{\boldsymbol{h}}}, \tag{9}$$

$$\rho_{\boldsymbol{h}} = \frac{{\boldsymbol{s_h}}^T C_{prior} \boldsymbol{s_h}}{V_{\boldsymbol{h}}}, \tag{10}$$

where the posterior update is larger when $\rho_{\boldsymbol{h}}$ takes larger value, so we call $\sqrt{\rho_{\boldsymbol{h}}}$ as the SNR for parameter estimation.

$$SNR_p = \sqrt{\rho_{\boldsymbol{h}}},$$

This $\rho_{\boldsymbol{h}}$ is the same with that defined in Eq. (1), which means the SNR for parameter estimation is consistent with the variance reduction in the posterior parameter distribution given the temporal mean statistics relative to the prior parameter distribution.

## 2.2 SNR for critical threshold estimation

The SNR for parameter estimation is designed to evaluate the quality of parameter estimation and is not for tipping prediction. In this subsection, we formulate SNR for critical threshold estimation. A saddle-node bifurcation point $x_c$ with critical forcing parameter $H_c$ satisfies the following equation:

$$F(x_c, H_c, \boldsymbol{\theta}) = 0. \tag{11}$$

Applying partial differentiation of the equation by parameter $\theta_i$, the following equation is derived:

$$J_c \frac{\partial \boldsymbol{x_c}}{\partial \theta_i} + \left.\frac{\partial F}{\partial H}\right|_{H=H_c} \frac{\partial H_c}{\partial \theta_i} + \left.\frac{\partial F}{\partial \theta_i}\right|_{H=H_c} = 0. \tag{12}$$

Around a saddle-node bifurcation point, the eigenvalue of the slowest mode is almost zero, which means there exists $w_c \in \mathbb{R}^n$ satisfying that ${w_c}^T J_c = 0$, and the following equation is derived by multiplying ${\boldsymbol{w_c}}^T$ on Eq. (12) from the left:

$$\frac{\partial H_c}{\partial \theta_i} = -\frac{{\boldsymbol{w_c}}^T \left.\frac{\partial F}{\partial \theta_i}\right|_{H=H_c}}{{\boldsymbol{w_c}}^T \left.\frac{\partial F}{\partial H}\right|_{H=H_c}}. \tag{13}$$

This equation shows that sensitivity of the critical threshold to a specific parameter is consistent with how sensitive the leading mode is to the parameter around the saddle. If we assume that the critical threshold of the perturbed system is linear to the parameter perturbation, the following equation can be derived:

$$\delta H_c = \boldsymbol{g}^T \boldsymbol{\delta\theta} \tag{14}$$

where $\boldsymbol{g}$ is $-\left(\frac{{\boldsymbol{w_c}}^T \left.\frac{\partial F}{\partial \boldsymbol{\theta}}\right|_{H=H_c}}{{\boldsymbol{w_c}}^T \left.\frac{\partial F}{\partial H}\right|_{H=H_c}}\right)^T$. Then, we derived the joint distribution of $D_{\boldsymbol{h}}$ and $\delta H_c$ using Eq. (13):

$$\begin{pmatrix} D_{\boldsymbol{h}} \\ \delta H_c \end{pmatrix} \sim N\left(\begin{pmatrix} 0 \\ 0 \end{pmatrix}, \begin{pmatrix} d_h & c_h \\ c_h & q \end{pmatrix}\right), \tag{15}$$

where we tentatively introduced $d_h = \boldsymbol{s_h}^T C_{prior} s_{\boldsymbol{h}} + V_{\boldsymbol{h}}$, $c_h = \boldsymbol{g}^T C_{prior} \boldsymbol{s_h}$ and $q = \boldsymbol{g}^T C_{prior} \boldsymbol{g}$. Here, we would like to derive the posterior distribution $\delta H_c | D_{\boldsymbol{h}}$ and its shrink from the prior uncertainty.

$$\delta H_c | D_{\boldsymbol{h}} \sim N\left(\frac{c_h}{d_h} D_{\boldsymbol{h}}, q - \frac{{c_h}^2}{d_h}\right), \tag{16}$$

$$\Delta_{H_c} = \frac{\pi_h}{1 + \pi_h}, \tag{17}$$

$$\pi_{\boldsymbol{h}} = \frac{\frac{{c_h}^2}{q d_h}}{1 - \frac{{c_h}^2}{q d_h}} = \frac{\left(\boldsymbol{g}^T C_{prior} \boldsymbol{s_h}\right)^2}{\left(\boldsymbol{g}^T C_{prior} \boldsymbol{g}\right)\left(\boldsymbol{s_h}^T C_{prior} \boldsymbol{s_h} + V_{\boldsymbol{h}}\right) - \left(\boldsymbol{g}^T C_{prior} \boldsymbol{s_h}\right)^2}, \tag{18}$$

where $\Delta_{H_c}$ is the reduction in the saddle uncertainty, and we call $\sqrt{\pi_h}$ as the SNR for critical threshold estimation.

$$SNR_T = \sqrt{\pi_h}.$$

## 2.3 Spectral Decomposition of Non-Normal Jacobians

The SNRs can be formulated using eigenvalues and eigenvectors of the Jacobian of the system. This helps us to numerically calculate the SNRs, especially when the system is close to tipping point and allows for analysis of how the SNR changes along with tipping point approaching. We formulated both the signal and noise using eigenvalues and eigenvectors and then show that the SNRs can be approximated using only those of slow subsystems.

Due to advective processes typical in climate models, $J$ is generally non-normal ($JJ^T \neq J^T J$). We assume that the Jacobian is diagonalizable utilizing the biorthogonal basis of right ($\boldsymbol{v}_k \in \mathbb{C}^n$) and left ($\boldsymbol{w}_k \in \mathbb{C}^n$) eigenvectors:

$$J = \sum_{k=1}^{n} \lambda_k \, \boldsymbol{v}_k \boldsymbol{w}_k^T, \quad \text{such that} \quad \boldsymbol{w}_i^T \boldsymbol{v}_j = \delta_{ij}, \tag{19}$$

where eigenvalues $\lambda_k \in \mathbb{C}$ are ordered by their real parts $\text{Re}(\lambda_1) \geq \text{Re}(\lambda_2) \geq \cdots$. We also assume $J$ is Hurwitz stable, $0 > \text{Re}(\lambda_1) \geq \text{Re}(\lambda_2) \geq \cdots$.

$$\delta \langle y \rangle = -\boldsymbol{h}^T J^{-1} U \boldsymbol{\delta\theta} = \sum_{k=1}^{n} \frac{(\boldsymbol{h}^T \boldsymbol{v}_k)\left(\boldsymbol{w}_k^T (U \boldsymbol{\delta\theta})\right)}{-\lambda_k}, \tag{20}$$

Then, we also decomposed the noise $V_{\boldsymbol{h}}$ into the eigenmodes and eigenvectors of the Jacobian $J$. $V_{\boldsymbol{h}}$ is includes observation noise and estimator variance, which is because we use an estimator of the mean field $\langle y \rangle$ from limited number of discrete observations. First, we assumed idealized observation setting, without any observation noise and with sufficient frequency and length of observation. We derived a stationary variance of the instantaneous observable $\Gamma_{\boldsymbol{h}}$:

$$\Gamma_{\boldsymbol{h}} = \boldsymbol{h}^T K(\infty)\boldsymbol{h} = \sum_{k=1}^{n}\sum_{q=1}^{n} c_{kq}\ (\boldsymbol{h}^T\boldsymbol{v}_k)(\boldsymbol{h}^T\boldsymbol{v}_q), \tag{21}$$

where $c_{kq} := -\frac{\sigma^2 \boldsymbol{w}_k^T \boldsymbol{w}_q}{\lambda_k+\lambda_q}$. Refer to A2 in the Appendix for the detailed derivation. $V_{\boldsymbol{h}}$ depends on number of observation and observation interval because it is an error of temporal mean estimator from discrete observation in a limited period:

$$V_{\boldsymbol{h}} := \mathrm{Var}(\hat{y}_T) = \frac{1}{N^2}\sum_{k=1}^{n}\sum_{q=1}^{n} c_{kq}\ (\boldsymbol{h}^T\boldsymbol{v}_k)(\boldsymbol{h}^T\boldsymbol{v}_q) I_k, \tag{22}$$

$$\begin{aligned} I_k &:= \sum_{i=1}^{N}\sum_{j=1}^{N} e^{-\lambda_k|i-j|\Delta t} = N\frac{1+\alpha_k}{1-\alpha_k} - 2\alpha_k\frac{1-\alpha_k^N}{(1-\alpha_k)^2}, \\ \alpha_k &:= e^{-\lambda_k\Delta t}. \end{aligned} \tag{23}$$

The full derivation is given in Appendix A3.

These equations include two important terms, $\boldsymbol{h}^T\boldsymbol{v}_k$ and $\boldsymbol{w}_k^T(U\boldsymbol{\delta\theta})$, which are observable alignments to the $k$-th eigenvector and the $k$-th mode sensitivity to the parameter. The first term $\boldsymbol{h}^T\boldsymbol{v}_k$ is dependent on observable, which implies that different observables show different value of SNR, while the second term $\boldsymbol{w}_k^T(U\boldsymbol{\delta\theta})$ does not depend on the observable and is determined only by parameters to be estimated.

In the subsequent analysis, we assume that the parameters are normalized using prior variance, and that different parameters are not correlated in prior. This simplifies the formulation of both SNRs for parameter estimation and critical threshold estimation,

$$SNR_p = \sqrt{\rho_{\boldsymbol{h}}} = \frac{|(\boldsymbol{h}^T J^{-1} U\mathbb{I})^T|}{\sqrt{V_{\boldsymbol{h}}}}, \tag{24}$$

$$SNR_T = \sqrt{\pi_{\boldsymbol{h}}} = \frac{|\boldsymbol{h}^T J^{-1} U\boldsymbol{g}|}{\sqrt{\|\boldsymbol{g}\|^2(||\boldsymbol{h}^T J^{-1} U||^2 + V_{\boldsymbol{h}}) - |\boldsymbol{h}^T J^{-1} U\boldsymbol{g}|^2}}, \tag{25}$$

where $\mathbb{I} \in \mathbb{R}^{\boldsymbol{p}}$ is an all-one vector. The $\sqrt{\pi_h}$ has only one part that changes as the system approaching the tipping point, $|\boldsymbol{h}^{\boldsymbol{T}} J^{-1} U\boldsymbol{g}|$.

The SNR are formulated as a summation of the eigenmodes of the Jacobian $J$, so we can evaluate the asymptotic behaviour of SNR as the system approaches a bifurcation point. As the tipping point is approached, we can ignore the contribution from faster-mode eigenvalues and eigenvectors of Jacobian to approximate the SNRs. Assuming that $|Re(\lambda_1)| \ll |Re(\lambda_{k+1})|$, …, $|Re(\lambda_n)|$) and the parameter sensitivity and observation variable are sensitive to the $1^{st}$ to kth modes, we formulated the signal and noise into the following equations:

$$\sum_{i=1}^{n} \frac{(\boldsymbol{h}^T \boldsymbol{v}_i)\left(\boldsymbol{w}_i^T (U\mathbb{I})\right)}{-\lambda_i} = \sum_{i=1}^{k} \frac{(\boldsymbol{h}^T \boldsymbol{v}_i)\left(\boldsymbol{w}_i^T (U\mathbb{I})\right)}{-\lambda_i} + \sum_{j=\mathrm{k}+1}^{n} \frac{(\boldsymbol{h}^T \boldsymbol{v}_j)\left(\boldsymbol{w}_j^T (U\mathbb{I})\right)}{-\lambda_1} \frac{-\lambda_1}{-\lambda_j} \tag{26}$$

$$\sum_{k=1}^{n} \sum_{q=1}^{n} c_{kq}\, (\boldsymbol{h}^T \boldsymbol{v}_k)(\boldsymbol{h}^T \boldsymbol{v}_q) = \sum_{i=1}^{k} \sum_{j=1}^{k} c_{ij}\, (\boldsymbol{h}^T \boldsymbol{v}_i)(\boldsymbol{h}^T \boldsymbol{v}_j) + \sum_{(i,j) \notin \{1,2,\ldots,k\} \times \{1,2,\ldots,k\}} -\frac{\sigma^2 \boldsymbol{w}_k^T \boldsymbol{w}_q}{\lambda_1 + \overline{\lambda_1}} (\boldsymbol{h}^T \boldsymbol{v}_i)(\boldsymbol{h}^T \boldsymbol{v}_j) \frac{-(\lambda_1 + \overline{\lambda_1})}{-(\lambda_k + \lambda_q)} \tag{27}$$

The second term in the righthand sides of both equations is negligible in this setting (see Appendix A.4 for its details). This means we do not need to know all the fast eigenmodes to approximate the SNR for parameter estimation. Note that the assumption on parameter sensitivity and observable alignments is influential to this approximation. If the parameter sensitivity and observable alignments are concentrated in the unextracted fast modes (($k+1$)-th, ($k+2$)-th,…, $n$-th modes), the signal and noise are not dominated by the extracted slow modes. In the subsequent experiments, we used the AMOC 5-box model, which only includes ocean process and spectral gap of the Jacobian is not large enough to ignore fast modes. Text S1 and Figure S1 and S2 in the Supplements showed this assumption that the SNR is potential to be dominated by slow modes using AMOC 5-box model coupled with Lorenz63 model.

# 3 Numerical Experiments with AMOC 5-box Model

## 3.1 AMOC 5-box Model

We conducted numerical experiments with the AMOC 5-box model to investigate the relationship between the SNR and practical predictability of climate tipping. The AMOC 5-box model is a low-order model that captures essential dynamics of the Atlantic Meridional Overturning Circulation (AMOC) and its response to freshwater forcing. We held the freshwater forcing fixed within each observation window and varied it across experiments.

The AMOC 5-box model is often used as an idealized ocean box model with multiple interacting salinity reservoirs, in such as Wood et al. (2019), Alkhayuon et al. (2019) and Lohmann and Gottwald. (2025). The boxes, labelled by $X \in \{N, S, T, IP, B\}$, represent Northern Atlantic Ocean, Southern Ocean, Tropical Atlantic Ocean, Indo-Pacific Ocean, and North Atlantic Deep Water, respectively. The boxes are coupled unidirectionally by the thermohaline overturning circulation $q$ and bidirectionally by the wind-driven circulation. The dynamical equation for the deep box $B$ can be eliminated by salt conservation, leaving four ODEs for $S_X$ with $X \in \{N, T, S, IP\}$.

The boxes are forced by an atmospheric freshwater flux $F_X$ multiplied by reference salinity $S_0 = 0.035$, modulated by $HA_X$ (with control parameter $H$) to emulate the effect of climate change. Temperatures $T_X$ are fixed everywhere except in the northern box, where it is assumed that $T_N = \mu q + T_0$ with global reference temperature $T_0$. We defined parameter $H$ as the forcing parameter for the climate-change freshwater anomaly. The overturning circulation $q$ is assumed to be proportional to the density difference between the northern and southern boxes, with a hydraulic constant $\lambda_p$:

$$q = \lambda_p \frac{\alpha (T_S - T_0) + \beta (S_N - S_S)}{1 + \lambda_p \alpha \mu}. \tag{28}$$

In the model, $q > 0$ corresponds to an AMOC “ON” state. In case of a reversed circulation ($q < 0$), the unidirectional coupling by the overturning flow is reversed, yielding a nonsmooth system (written using the Heaviside function $\Theta(\cdot)$):

$$\begin{gathered}
V_N \frac{\mathrm{d}S_N}{\mathrm{d}t} = |q|[\Theta(q)(S_T - S_B) + S_B - S_N] + K_N (S_T - S_N) - (F_N + HA_N)S_0, \\
V_T \frac{\mathrm{d}S_T}{\mathrm{d}t} = |q|[\Theta(q)(\gamma S_S + (1 - \gamma)S_{IP} - S_N) + S_N - S_T] \\
+ K_S (S_S - S_T) + K_N (S_N - S_T) - (F_T + HA_T)S_0, \\
V_S \frac{\mathrm{d}S_S}{\mathrm{d}t} = \gamma|q|[\Theta(q)(S_B - S_T) + S_T - S_S] + K_{IP}(S_{IP} - S_S) + K_S(S_T - S_S) \\
+ \eta(S_B - S_S) - (F_S + HA_S)S_0, \\
V_{IP} \frac{\mathrm{d}S_{IP}}{\mathrm{d}t} = (1 - \gamma)|q|[\Theta(q)(S_B - S_T) + S_T - S_{IP}] + K_{IP}(S_S - S_{IP}) - (F_{IP} + HA_{I⍰⍰})S_0.
\end{gathered} \tag{29}$$

where the parameters in Eq. (28) and (29) are listed in Table 1.

Additive noise can be included to obtain stochastic differential equations:

$$dS_X = f_X(S_X, H)\, dt + \sigma_X\, dW_X, \qquad X \in \{N, T, S, IP\}, \qquad \sigma_X = 10^{-6}, \tag{30}$$

where $f_X(S_X, H)$ denotes the deterministic drift implied by Eq. (29) and $W_X$ are independent Wiener processes. $S_B$ is derived via conservation law of total salinity using $S_N$, $S_T$, $S_S$, and $S_{IP}$.

**Table1.** Parameter values used for the five-box model (adapted from the FAMOUS A1xCO2 calibration in Lohmann and Gottwald (2025). Figure 1 describes the conceptual meaning of the boxes.)

| Parameter | Value | Meaning |
| --- | --- | --- |
| $V_N$ ($\mathrm{m}^3$) | $3.683 \times 10^{16}$ | Volume of the North Atlantic box ($N$) |
| $F_N$ ($\mathrm{m}^3\ \mathrm{s}^{-1}$) | $0.375 \times 10^6$ | Background freshwater flux into $N$ |
| $V_T$ ($\mathrm{m}^3$) | $5.151 \times 10^{16}$ | Volume of the Tropical Atlantic box ($T$) |
| $F_T$ ($\mathrm{m}^3\ \mathrm{s}^{-1}$) | $-0.723 \times 10^6$ | Background freshwater flux into $T$ |
| $V_S$ (m$^3$) | $10.28 \times 10^{16}$ | Volume of the Southern Ocean/Atlantic box ($S$) |
| $F_S$ (m$^3$ s$^{-1}$) | $1.014 \times 10^{6}$ | Background freshwater flux into $S$ |
| $V_{IP}$ (m$^3$) | $21.29 \times 10^{16}$ | Volume of the Indo-Pacific box ($IP$) |
| $F_{IP}$ (m$^3$ s$^{-1}$) | $-0.666 \times 10^{6}$ | Background freshwater flux into $IP$ |
| $V_B$ (m$^3$) | $88.12 \times 10^{16}$ | Volume of the deep/bottom box ($B$) |
| $F_B$ (m$^3$ s$^{-1}$) | $0$ | Background freshwater flux into $B$ |
| $A_N$ | $0.194$ | Pattern coefficient for the climate-change freshwater anomaly in $N$ (scaled by $H$) |
| $\eta$ (m$^3$ s$^{-1}$) | $66.061 \times 10^{6}$ | Wind-driven exchange between $S$ and $B$ |
| $A_T$ | $0.597$ | Pattern coefficient for the climate-change freshwater anomaly in $T$ (scaled by $H$) |
| $\gamma$ | $0.1$ | Fraction of overturning flow routed through $S$ (vs. $IP$) |
| $A_S$ | $-0.226$ | Pattern coefficient for the climate-change freshwater anomaly in $S$ (scaled by $H$) |
| $\lambda$ (m$^6$ kg$^{-1}$ s$^{-1}$) | $2.66 \times 10^{7}$ | Hydraulic constant linking density contrast to $q$ |
| $A_{IP}$ | $-0.565$ | Pattern coefficient for the climate-change freshwater anomaly in $IP$ (scaled by $H$) |
| $\mu$ ($^\circ$C m$^{-3}$ s) | $7.0 \times 10^{-8}$ | Linear feedback $T_N = \mu q + T_0$ |
| $K_N$ (m$^3$ s$^{-1}$) | $5.439 \times 10^{6}$ | Wind-driven/gyre exchange between $N$ and $T$ |
| $T_S$ ($^\circ$C) | $5.571$ | Fixed temperature in the southern box |
| $K_S$ (m$^3$ s$^{-1}$) | $3.760 \times 10^{6}$ | Wind-driven/gyre exchange between $S$ and $T$ |
| $T_0$ ($^\circ$C) | $3.26$ | Global reference temperature |
| $K_{IP}$ (m$^3$ s$^{-1}$) | $89.778 \times 10^{6}$ | Wind-driven/gyre exchange between $S$ and $IP$ |
| $S_0$ | $0.035$ | Reference salinity used to convert freshwater flux to salinity forcing |
| $\alpha$ | $0.12$ | Thermal expansion coefficient in the equation of state |
| $\beta$ | $790$ | Haline contraction coefficient in the equation of state |

## 3.2 Numerical approximation of SNR

We numerically approximated the SNR for the AMOC 5-box model. We approximated the eigenvalues and eigenvectors of the Jacobian $J$ at the stable fixed point for each value of the control parameter $H$. The observation vector $\boldsymbol{h}$ was chosen to represent the salinity in the northern box $N$, a key indicator of AMOC strength. The eigenvalue and eigenvector calculations were performed using the Jacobian by central difference approximation:

$$J_{ij} \approx \frac{F_i(\boldsymbol{x}_0 + \epsilon \boldsymbol{e}_j) - F_i(\boldsymbol{x}_0 - \epsilon \boldsymbol{e}_j)}{2\epsilon}, \tag{31}$$

where $\epsilon$ is a small perturbation parameter defined as $\epsilon = 10^{-8}$ and $F_i$ is the $i$-th component of the dynamical system $\dot{\boldsymbol{x}} = \boldsymbol{F}(\boldsymbol{x}; H)$. The parameter sensitivity matrix $U$ is also approximated by central difference approximation. The eigenvalues $\lambda_k$ and right eigenvectors $\boldsymbol{v_k}$ of $J$ are computed with the SciPy, which adopts QR algorithms and back-substitution.

We form the matrix $V$ by stacking the right eigenvectors $v_k$ as columns. We compute $W = V^{-1}$ using LU factorization and take its kth row, $\boldsymbol{w_k}$ as the corresponding left eigenvector. We then evaluate the spectral expressions for the SNRs using the eigenvalues and the left and right eigenvectors.

We also approximated the SNRs of parameter estimation and critical threshold estimation using prior mean parameter. An approximation based on the prior distribution is indicated by a tilde.

$$\widetilde{\sqrt{\rho_{\boldsymbol{h}}}} = \frac{\left\| \boldsymbol{h}^T \widetilde{J^{-1}} \widetilde{U} \right\|}{\sqrt{\widetilde{V_{\boldsymbol{h}}}}}, \tag{32}$$

$$\widetilde{\sqrt{\pi_{\boldsymbol{h}}}} = \frac{\left| \boldsymbol{h}^T \widetilde{J^{-1}} \widetilde{U} \widetilde{\boldsymbol{g}} \right|}{\sqrt{\|\widetilde{\boldsymbol{g}}\|^2 (\left\| \boldsymbol{h}^T \widetilde{J^{-1}} \widetilde{U} \right\|^2 + \widetilde{V}_{\boldsymbol{h}}) - \left| \boldsymbol{h}^T \widetilde{J^{-1}} \widetilde{U} \widetilde{\boldsymbol{g}} \right|^2}}, \tag{33}$$

where $\widetilde{\boldsymbol{g}}$ requires the critical eigenvectors $\widetilde{w_c}$ and critical threshold $H_c$ and they are determined using damped Newton method. Refer to Appendix A.5 for the detailed description.

# 4 Experimental Design

To confront the analytical SNR theory with actual data assimilation performance, we conducted Observing System Simulation Experiments (OSSEs) using Ensemble Kalman Sampler (EKS) by Dunbar et al. (2022). The goal is to evaluate how effectively the system can correct initial misspecifications in the 2-dimensional parameter $\beta$ and $\lambda_p$ or 3-dimensional parameter $K_S$, $\eta$ and $K_{IP}$ under a finite observation window $T_{\text{obs}}$.

Each configuration corresponds to a Bayesian inverse problem, and it is worth showing explicitly which posterior the sampler targets. Writing $\theta \in \mathbb{R}^2$ or $\theta \in \mathbb{R}^3$ for the calibrated parameters, the forward map $\mathcal{G}: \mathbb{R}^m \rightarrow \mathbb{R}$ $(m = 2, 3)$ returns the time average of the chosen observable ($S_N$, $S_T$, $S_S$, $S_{IP}$ or $S_B$) along a stochastic model integration at parameters $\theta$,

$$\widehat{\mathcal{G}(\theta)} = \frac{1}{N_{fwd}} \sum_{k=1}^{N_{fwd}} g_k^{\theta}, \qquad N_{fwd} = \frac{T_{fwd}}{\Delta t_{\text{obs}}}. \tag{34}$$

where we use a window with $T_{fwd} = 2000yr$ longer than the observation window to accurately approximate $\widehat{\mathcal{G}(\theta)}$, value of forward map $\mathcal{G}(\theta)$, from simulated value of observable $g_k^{\theta}$. mitigate the effect of uncertainty in the forward map. The synthetic observation $y = \mathcal{G}(\theta^*) + \eta$ was generated once at the true parameters $\theta^*$, and the target posterior density is as follows:

$$\pi(\theta \mid y) \propto \exp(-\Phi(\theta)), \Phi(\theta) = 1/2\,(\mathcal{G}(\theta) - y)^T {\Gamma_{\text{obs}}}^{-1} (\mathcal{G}(\theta) - y) + 1/2\,(\theta - \theta_0)^T C_0^{-1} (\theta - \theta_0). \tag{35}$$

The Gaussian prior $\mathcal{N}(\theta_0, C_0)$ combined with a Gaussian likelihood whose covariance $\Gamma_{\text{obs}}$, which is a covariance matrix representing the sum of observation error and errors in the temporal mean estimator from the discrete observation. Because $\mathcal{G}$ is generally nonlinear, the EKS ensemble is an approximate (exact in the Gaussian-linear limit) sampler of the posterior (35). All reported posterior statistics are ensemble statistics after $40$ iterations with $200$ ensemble members.

We employed a gaussian prior for both $(\beta, \lambda_p)$ and $(K_S, \eta, K_{IP})$ with a standard deviation, whose details are shown in Table 3. Crucially, we introduced a deliberate bias to the prior mean of $\lambda_p$ to test the model’s capacity to overcome incorrect initial knowledge in a 2-parameter case, while we also introduced some biases to all the parameters in 3-dimensional parameter cases. We performed a sweep across five hosing values, $H \in \{0.15,0.22,0.25,0.28,0.30\}$ to generate the synthetic true data with a synthetic true parameter. Note that we modulated the interval between these values because we would like to see the case with $H = 0.22$ where SNR of $S_N$ takes a relatively small value (see Figure 3). For each case, we independently tested five observables, ($S_N$, $S_T$, $S_S$, $S_{IP}$ and $S_B$). We added observation noise to the synthetic data to mimic real-world measurement errors, which is assumed to be i.i.d. Gaussian with a standard deviation of $30\%$ of the sample standard deviation estimated from the sufficiently long time series data with the synthetic true parameter values and forcing value. We tested 20 seeds for each configuration to ensure statistical robustness to random observation noise. EKS requires us to specify the covariance of the assimilated observable, $\Gamma_{\text{obs}}$. In section 2, the noise of temporal mean estimator was formulated, and we defined $\Gamma_{\text{obs}}$ by combining the noise and observation noise $V_{\boldsymbol{h}}$:

$$\Gamma_{\text{obs}} = \frac{(\text{frac} \cdot \hat{\sigma}_y)^2}{N_{\text{obs}}} + V_{\boldsymbol{h}} \tag{36}$$

**Table 2.** Parameter values used for the Ensemble Kalman Sampler (EKS) experiments with the AMOC 5-box model.

| **Quantity** | **Value** |
| --- | --- |
| Hosing values $H$ | $\{0.15, 0.22, 0.25, 0.28, 0.3\}$ |
| Observation windows $T_{\text{obs}}$ | $\{100, 200, 500, 1000\}$ yr |
| Record-noise seeds $n_{\text{seeds}}$ | 20 |
| Ensemble size $n_{\text{ens}}$ | 200 |
| EKS iterations $n_{\text{iter}}$ | 40 |
| Recording resolution | $1$ yr |
| Observation-noise fraction | $0.3$ |
| Diagonal regularization | $10^{-8} \times$ each diagonal entry of $\Gamma$ |
| Prior on $\beta$ | $\mathcal{N}(790,\ 29.66^2)$ |
| Prior on $\lambda_p$ | $\mathcal{N}(2.85 \times 10^7,\ 1.070 \times 10^6)$ |
| Sampler | ALDI (Appendix A.6. to see the algorithm) |
| Step-size scheduler | EKS Stable Scheduler |

**Table 3.** The prior parameter distribution with three parameter settings.

| | Unbiased | Positive biased | Negative biased |
|---|---|---|---|
| Prior on $\kappa_S$ | $\mathcal{N}(3.76 \times 10^6,\ 1.41 \times 10^5)$ | $\mathcal{N}(4.02 \times 10^6,\ 1.51 \times 10^5)$ | $\mathcal{N}(3.51 \times 10^6,\ 1.32 \times 10^5)$ |
| Prior on $\eta$ | $\mathcal{N}(6.67 \times 10^7,\ 2.48 \times 10^6)$ | $\mathcal{N}(7.07 \times 10^7,\ 2.65 \times 10^6)$ | $\mathcal{N}(6.18 \times 10^7,\ 2.32 \times 10^6)$ |
| Prior on $\kappa_{IP}$ | $\mathcal{N}(8.98 \times 10^7,\ 3.37 \times 10^6)$ | $\mathcal{N}(9.60 \times 10^7,\ 3.61 \times 10^6)$ | $\mathcal{N}(8.39 \times 10^7,\ 3.15 \times 10^6)$ |

To quantify the performance of the parameter estimation, we define the performance metric $\widetilde{\Delta_{\boldsymbol{\theta}}}$ as covariance improvement relative to prior covariance matrix:

$$\widetilde{\Delta_{\boldsymbol{\theta}}} = tr\left[\left(P - P_{post}\right)P^{-1}\right]. \tag{37}$$

The $\widetilde{\Delta_{\boldsymbol{\theta}}}$ of $0.0$ indicates that the observation provides no information to correct the prior bias, whereas $1.0$ signifies perfect identification. We also evaluated the reduction of variance in estimating critical forcing parameter. We estimated the critical forcing parameter $H_c$ on each posterior sample and calculated the mean squared error of the estimated critical forcing parameter to the true critical forcing parameter. Note that the critical forcing parameter $H_c$ on each posterior sample is estimated through using damped Newton method introduced in section 3.2. The variance reduction $\widetilde{\Delta_{H_c}}$ is empirically estimated using ensembles as the following equation:

$$\widetilde{\Delta_{H_c}} = \frac{\widetilde{V_{pri}^{H_c}} - \widetilde{V_{post}^{H_c}}}{\widetilde{V_{pri}^{H_c}}}, \tag{38}$$

where $\widetilde{V_{pri}^{H_c}}$ and $\widetilde{V_{post}^{H_c}}$ are empirically estimated variances from the prior and posterior ensembles. Then, we evaluated the tipping prediction accuracy based on the difference between $P_{\text{tip}}^{\text{post}}$ and $P_{\text{tip}}^{\text{true}}$. $P_{\text{tip}}^{\text{post}}$ and $P_{\text{tip}}^{\text{true}}$ are calculated by the ratio of ensemble members showing tipping to all the ensemble members. Each posterior ensemble ($200$ members) is pushed forward through four tipping scenarios, *safe* ($H$ held at the observation level), *marginal* (sustained $H = 0.315$), *extreme* (sustained $H = 0.323$) for 1300 yr and *overshoot* (ramp to $H = 0.326$ over $400$ yr, hold for 1300 yr, and return), for $2100$ yr. The resulting tipping probability $P_{\text{tip}}^{\text{post}}$ is compared with the truth $P_{\text{tip}}^{\text{true}}$ obtained from the same protocol under the true parameters and perturbed initial conditions.

# 5 Results

We first examined spectral properties of the AMOC 5-box model and confirmed that the system shows bifurcation at the critical value $H_c$ of the hosing parameter $H$. Then, we evaluated the SNR of the AMOC 5-box model along the “on” branch, computed from the equation (Eq. (6)) using numerically approximated leading eigenmode $\lambda_1$ and associated right and left eigenvectors $\boldsymbol{v_1}$ and $\boldsymbol{w_1}$. We finally showed the relationsip between the SNR and the practical predictability of climate tipping. Note that in the section 5.2, we only showed the results with $T_{obs} = 500$, which is a sufficiently long time compared to the system time scale, which is 300yr at most.

## 5.1 Spectral Properties and SNR of AMOC 5-box model

Figure 1 showed that the Jacobian of the AMOC 5-box model has a leading pair of eigenvalues in the complex plane around the bifurcation point. Around $H = 0.15$ the switch of the leading eigenmode is observed. When it comes to $H > 0.15$, the slow pair $\lambda_{1,2}$ is complex at every experimental $H$ and moves towards the origin as the bifurcation threshold is approaching, while $\lambda_3$ and the fast mode $\lambda_4$ barely move. This clearly shows that the AMOC 5-box model shows a bifurcation as the hosing parameter $H$ approaches the critical value $H_c$. Note that the bifurcation is a saddle-node bifurcation because a leading pair of complex eigenvalues in Figure 1 collapses on real axis before reaching bifurcation point.

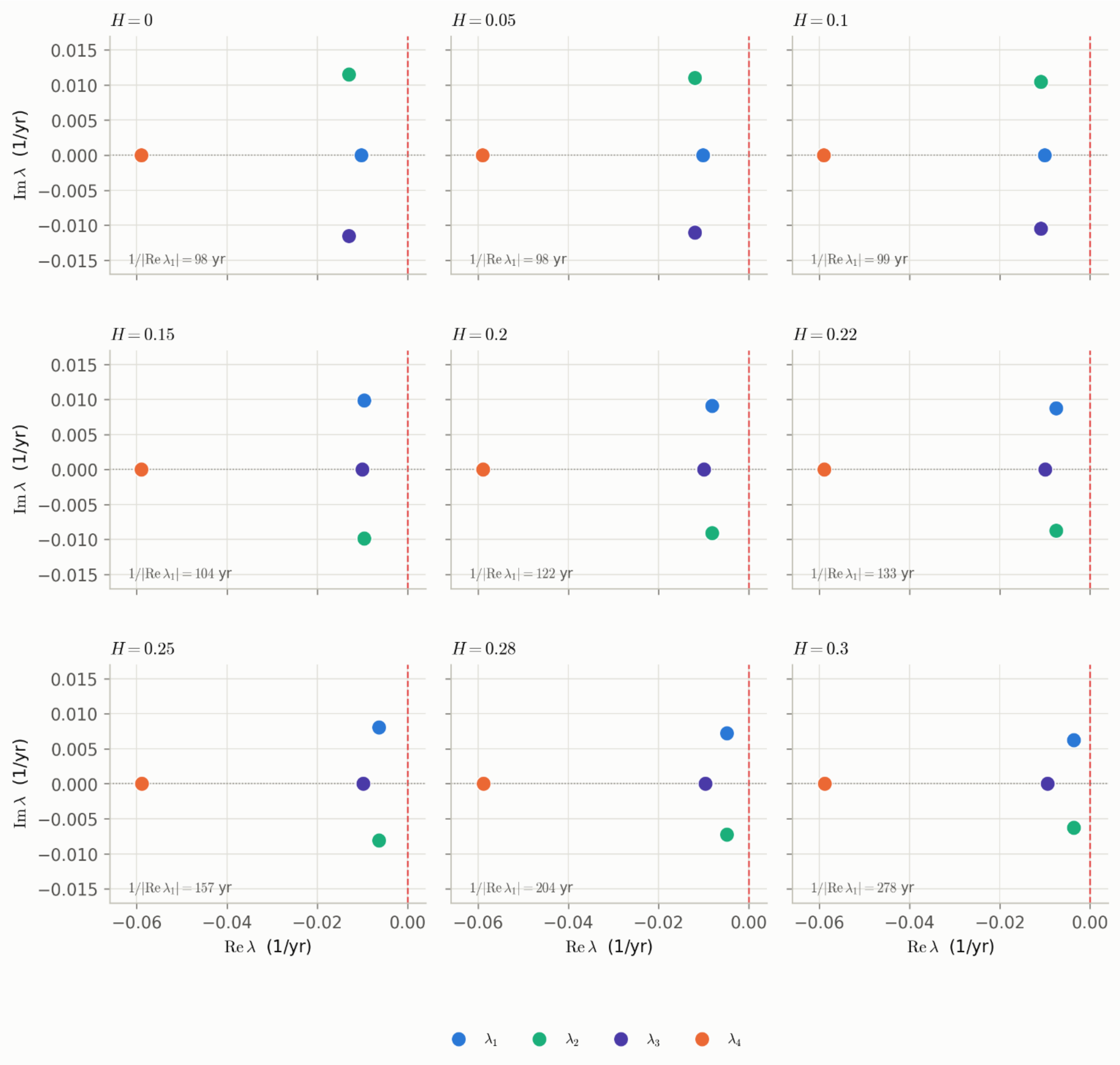

**Figure 1.** The four eigenvalues of the five-box Jacobian $J = \nabla F$ in the complex plane at the six hosing values. The colours distinguish the eigenvalue index $\lambda_1, \ldots, \lambda_4$, and the red dashed line marks the bifurcation point $\mathrm{Re}\,\lambda = 0$. The $\lambda_1, \lambda_2, \lambda_3, \lambda_4$ are plotted in blue, green, purple and orange, respectively.

Figure 2 (a) shows that the ratio of the slowest eigenvalues is smaller by around 10 times even at $H = 0.30$ than the fourth eigenmode, where the closest setting to the critical forcing parameter in our subsequent numerical experiments. Figures 2 (b,c,d) show different observables have different alignments to eigenvectors. The alignment $|\cos\angle(\boldsymbol{h}, \boldsymbol{v_1})| = \frac{|\boldsymbol{h}^T \boldsymbol{v}_1|}{|\boldsymbol{h}| \cdot |\boldsymbol{v}_1|}$, for instance, is highest in $S_N$ followed by $S_T$ . $S_B$ has the third highest sensitivity to the leading mode. $S_S$ and $S_{IP}$ has extremely low sensitivity to the leading mode especially when $H < 0.25$. e alignment of observables changes as the forcing parameter $H$ changes, but the change is small except for $S_T$ alignment to the third eigenvectors (Figure 2(c)).

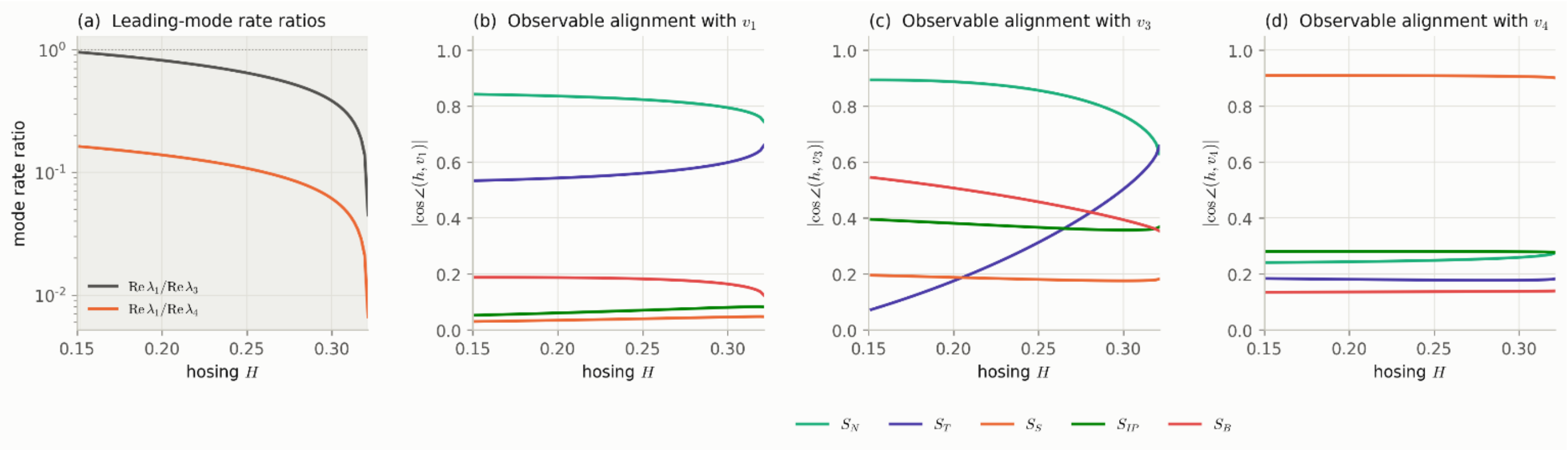

**Figure 2.** (a) The ratio of decay rate of the slowest modes with the other modes depending on the forcing $H$ over the window $H \in [0.15,0.3215]$. The horizontal axis is the forcing parameter, while the vertical axis is the ratio of $Re(\lambda_1)$ to $Re(\lambda_3)$ (black line) and $Re(\lambda_1)$ to $Re(\lambda_4)$ (orange line). (b), (c) and (d) show an alignment $|\cos\angle(h, v_1)| = \frac{|\boldsymbol{h}^T\boldsymbol{v}_1|}{|\boldsymbol{h}|\cdot|\boldsymbol{v}_1|}$, $|\cos\angle(h, v_3)| = \frac{|\boldsymbol{h}^T\boldsymbol{v}_3|}{|\boldsymbol{h}|\cdot|\boldsymbol{v}_3|}$ and $|\cos\angle(h, v_4)| = \frac{|\boldsymbol{h}^T\boldsymbol{v}_4|}{|\boldsymbol{h}|\cdot|\boldsymbol{v}_4|}$ of the observables, respectively. Those panels have five different coloured which represent the results with different observables. The light green, blue, orange, green and red lines are the results with $S_N$, $S_T$, $S_S$, $S_{IP}$ and $S_B$, respectively. The horizontal axis is the forcing parameter, while the vertical axis is the alignment to different leading eigenvectors.

Figure 3(a) showed that in the case of 2-dimensional unknown parameters, $S_T$ has the highest $SNR_p$ among the five observables, followed by $S_B$. $S_N$ has the third largest $SNR_p$ around the bifurcation threshold, while it takes extremely low $SNR_p$ around $H = 0.22$. Note that this vanishing of the $SNR_p$ is because the contribution from the leading mode $Re\left(\frac{(\boldsymbol{h}^T\boldsymbol{v}_1)\left(\boldsymbol{w}_1^T(U\mathbb{I})\right)}{-\lambda_1}\right)$ goes to zero, which is caused by $\frac{(\boldsymbol{h}^T\boldsymbol{v}_1)\left(\boldsymbol{w}_1^T(U\mathbb{I})\right)}{-\lambda_1}$ crossing imaginary axis in complex plain as $H$ crosses over $H = 0.22$ (Figure S3). Figure S4 in the Supplements shows that both signal and noise increase as the tipping point is approached, especially of observables well aligned with leading eigenvectors. Then, the $S_{IP}$ and $S_S$ have the lowest $SNR_p$ among the five observables. In the case of 3-dimensional unknown parameters, $S_S$ has the highest $SNR_p$ at all the hosing parameter, followed by $S_{IP}$ and $S_N$. $S_T$ showed significant increase in its SNR as tipping point approaches when $H > 0.23$ (Figure 3(b)). Figure 4(a) showed in the case of 2-dimensional unknown parameters, observables with higher $SNR_p$ have higher $SNR_T$, although this relationship cannot be found in in the case of 3-dimensional unknown parameters (Figure 4(b)). $S_N$ is the observable with highest $SNR_T$ followed by $S_S$. $S_T$ showed significant increase in its $SNR_p$ when $H > 0.22$ where the $SNR_T$ of $S_T$ is almost zero as the same reason with $SNR_p$ of $S_N$ around $H = 0.22$. This means the three unknown parameters include insensitive parameters to the climate tipping. When we focus on the ranking of observables, $S_T$ and $S_N$, which have higher alignment with the leading modes, rank higher among the candidate observables by $SNR_T$ than by $SNR_p$. Overall, there is no general tendency that SNRs increase or decrease as the tipping point is approached and it depends on observable selection.

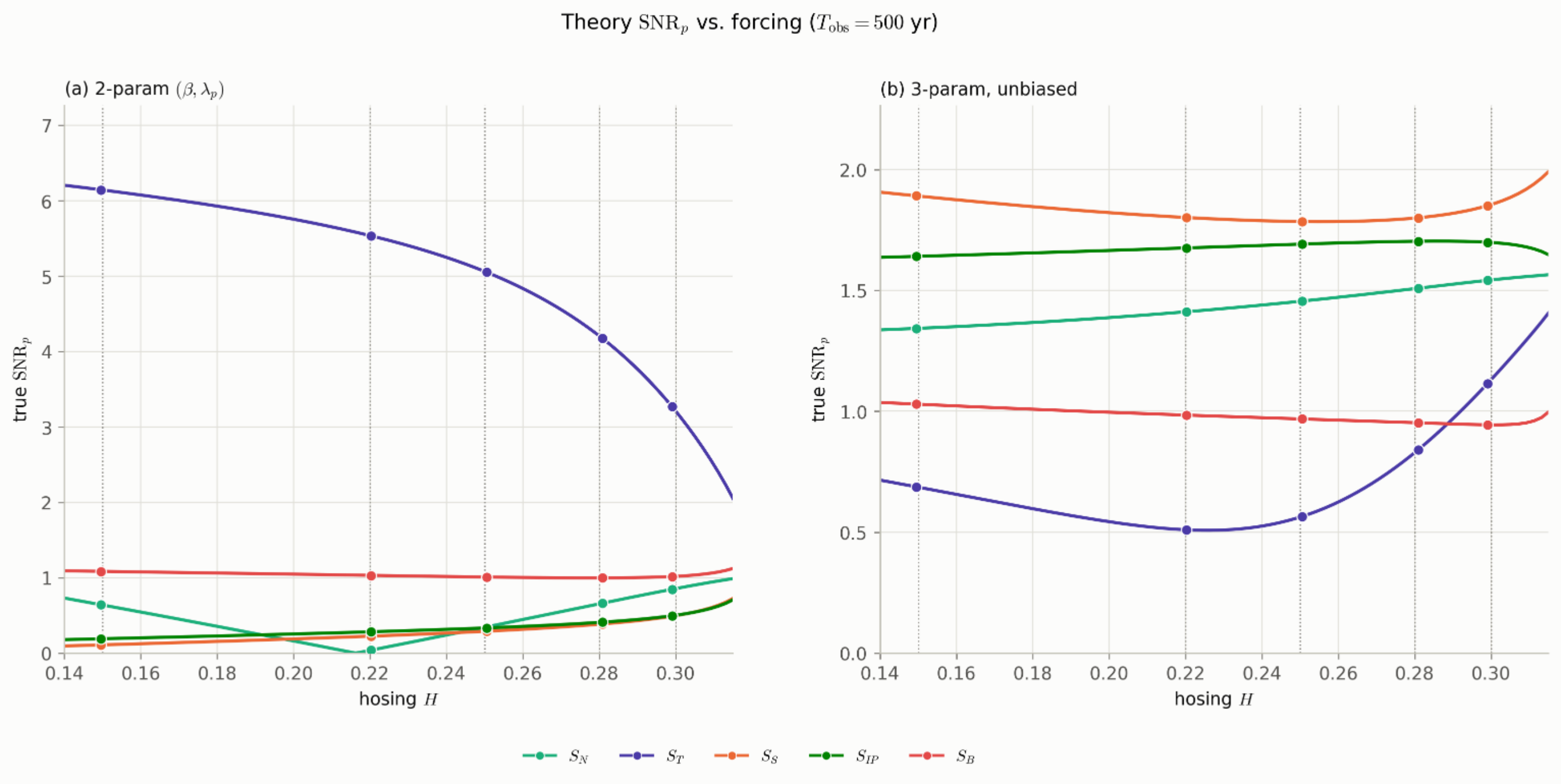

**Figure 3.** (a) SNR for parameter estimation of 2-dimensional parameters and (b) of 3-dimensional parameters. The light green, blue, orange, green and red lines are the $SNR_p$ with $S_N$, $S_T$, $S_S$, $S_{IP}$ and $S_B$, respectively. The dots are the $SNR_p$ at $H = 0.15, 0.22, 0.25, 0.28$ and $0.30$, where the numerical experiments with AMOC 5-box model is conducted.

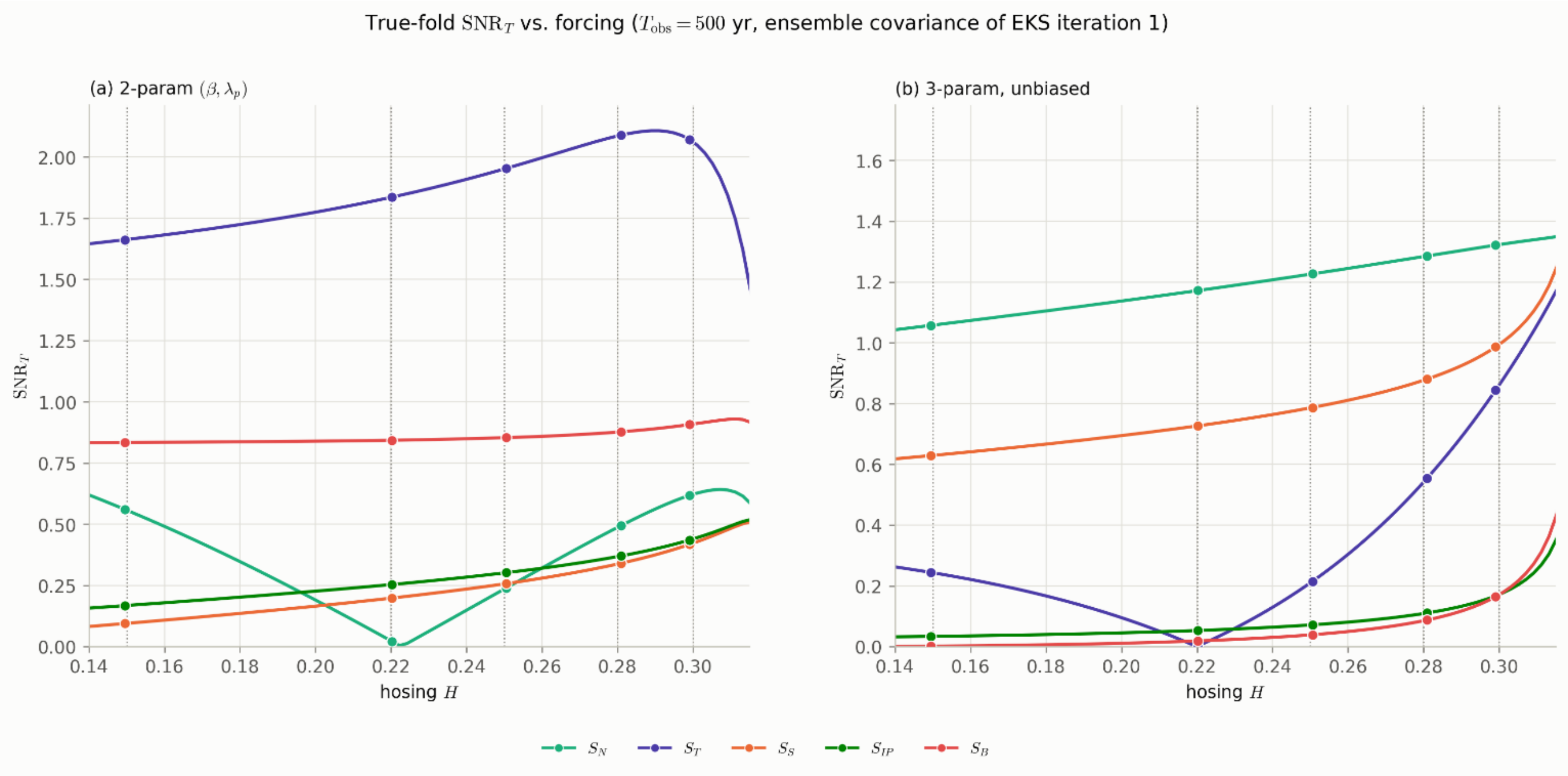

**Figure 4.** (a) SNR for critical threshold estimation of 2-dimensional parameters and (b) of 3-dimensional parameters. The light green, blue, orange, green and red lines are the $SNR_T$ with $S_N$, $S_T$, $S_S$, $S_{IP}$ and $S_B$, respectively. The dots are the $SNR_T$ at $H = 0.15, 0.22, 0.25, 0.28$ and $0.30$, with which the numerical experiments using AMOC 5-box model are conducted.

## 5.2 SNR and Practical Predictability of Climate Tipping

Figure 5 showed the estimated parameter distribution and the pushforward posterior simulations with the estimated posterior parameters as an example of the EKS experiments with 2 unknown parameters and illustrated that the parameter estimation and posterior prediction strongly depend on observation variable selection. For instance, the observable $S_T$ and $S_B$ showed a relatively better performance in the parameter estimation and posterior prediction, while the other three observables, $S_N$, $S_{IP}$ and $S_S$ showed poor performances in the parameter estimation and posterior prediction. The statistical summary of the parameter estimation, critical threshold estimation and tipping prediction in Figure 6 showed that the rankings of effective observation variables for better parameter estimation and tipping prediction are also different among unknown parameter settings. While Figure 6(a,e,i), which are the results with 2-dimensional unknown parameters, showed that the parameter estimation performance is at highest when $S_T$ is used as an observation variable followed by $S_B$. $S_N$ showed significant improvement in its accuracy of critical threshold estimation and tipping prediction when $H > 0.22$. This result is consistent with the SNRs shown in Figure 3 and 4. These results well demonstrated that the SNR is potential to be a good indicator of performances of parameter estimation and prediction of climate tipping.

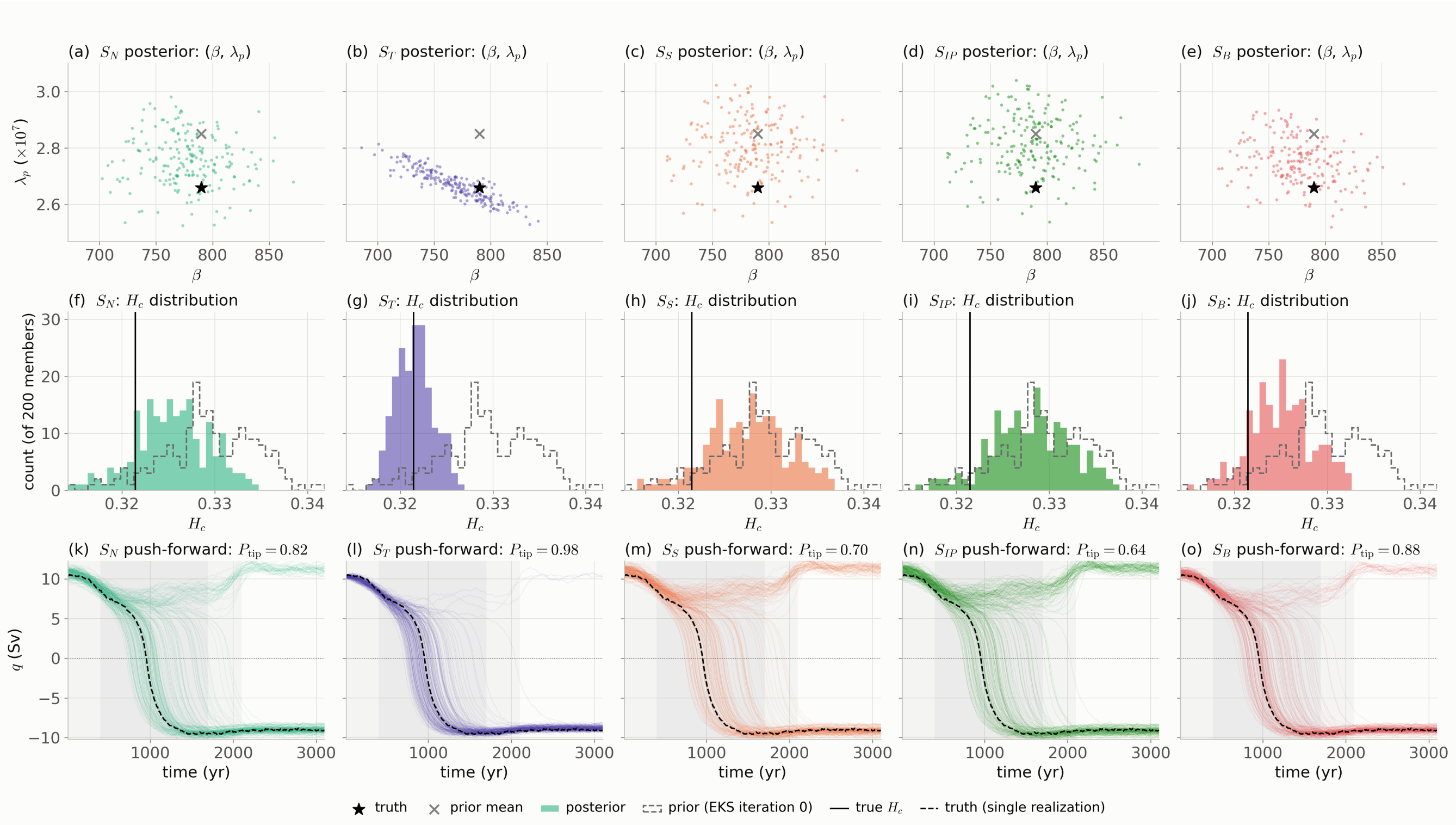

**Figure 5.** Example of the EKS experiments for the five observables ($S_N$, $S_T$, $S_S$, $S_{IP}$ and $S_B$) at $H = 0.28$. The top row (a,b,c,d,e) shows the estimated parameter distribution in the log-parameter space, with the true parameter values marked by red crosses. The middle row (f,g,h,I,j) shows histograms of the estimated critical thresholds using the posterior parameter ensembles. The bottom row (k,l,m,n,o) shows the pushforward posterior simulations with the estimated posterior parameters under overshooting scenario, compared to the synthetic true simulation (black line). The (a,f,k), (b,g,l), (c,h,m), (d,i,n),and (e,j,o) represent the performance of $S_N$, $S_T$, $S_S$, $S_{IP}$ and $S_B$ respectively.

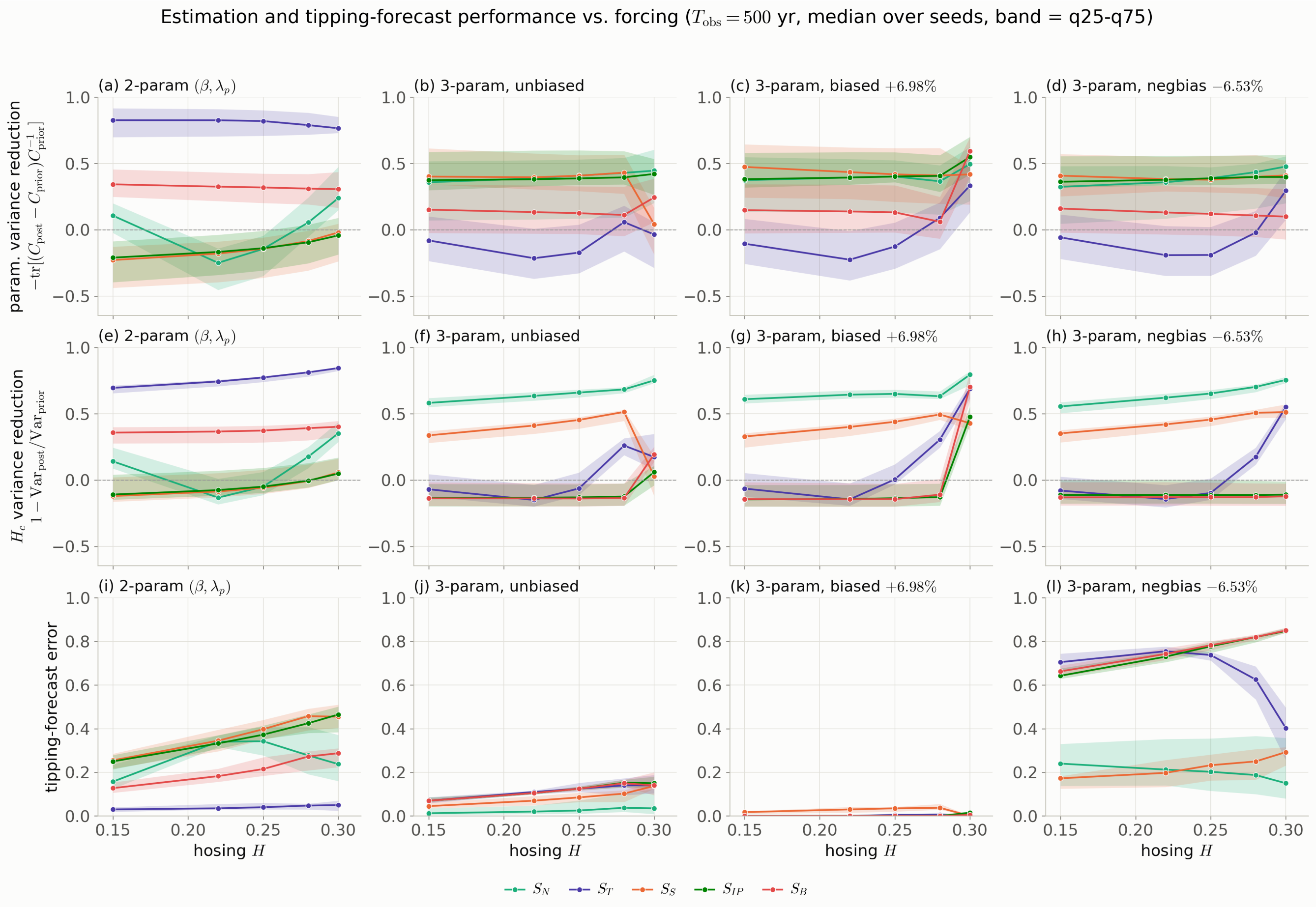

**Figure 6.** Statistical summary of the EKS experiments for the five observables ($S_N$, $S_T$, $S_S$, $S_{IP}$ and $S_B$) at five hosing values ($H \in \{0.15,0.22,0.25,0.28,0.30\}$) when $T_{obs} = 500$yr. The top and middle rows show variance reductions relative to the corresponding prior variances for the estimated parameters and the critical threshold $H_c$, respectively. The vertical axis shows the variance reduction in the critical threshold. The bottom row shows tipping prediction error computed using the EKS-based approximate posterior parameter ensembles. The vertical axis shows the tipping prediction error. In all the panels, the horizontal axis is the forcing parameter $H$. Light green, blue, orange, green and red lines are the $SNR_T$ with $S_N$, $S_T$, $S_S$, $S_{IP}$ and $S_B$, respectively. Lines show the median, and shaded bands indicate the interquartile range (25th–75th percentiles) across 20 repetitions of each experiment, with different random seeds used to generate observation noise.

Figure 7 showed that the $SNR_T$ is well consistent with performances of estimating critical threshold. Figure 7(a, e, i) show that in the case of 2-dimensional parameter estimation, both SNRs are consistent with variance reduction in critical threshold parameter. On the other hand, in the case of 3-dimensional parameter estimation, as shown in Figure 7(b, f, j), (c, g, k), and (d, h, l), $SNR_P$ is not consistent with performances of estimating critical threshold, and only $SNR_T$ works as a metric of the critical threshold estimation. Specifically, $S_{IP}$ and $S_B$, which do not improve the accuracy of estimating the critical threshold, have high $SNR_P$ and low $SNR_T$. This well demonstrated that $SNR_T$ is a good metric of performances in estimating the critical threshold.

The performances of climate tipping prediction are not always consistent with the variance reduction in the critical threshold or $SNR_T$. In Figure 8(i,j,k,l) and 8(m,n,o,p), there are several cases where the tipping prediction error decreases as $SNR_T$ increases. On the other hand, in Figure 8 (a,b,c,d) and (e,f,g,h), the relationship between $SNR_T$ and tipping prediction error does not hold, especially when some biases in prior parameter distribution are introduced. Higher-$SNR_T$ observable reduces variance in the posterior parameter distribution, which can cause convergence of the posterior parameter ensembles around biased posterior mean parameters and in the end lead to biased tipping prediction.

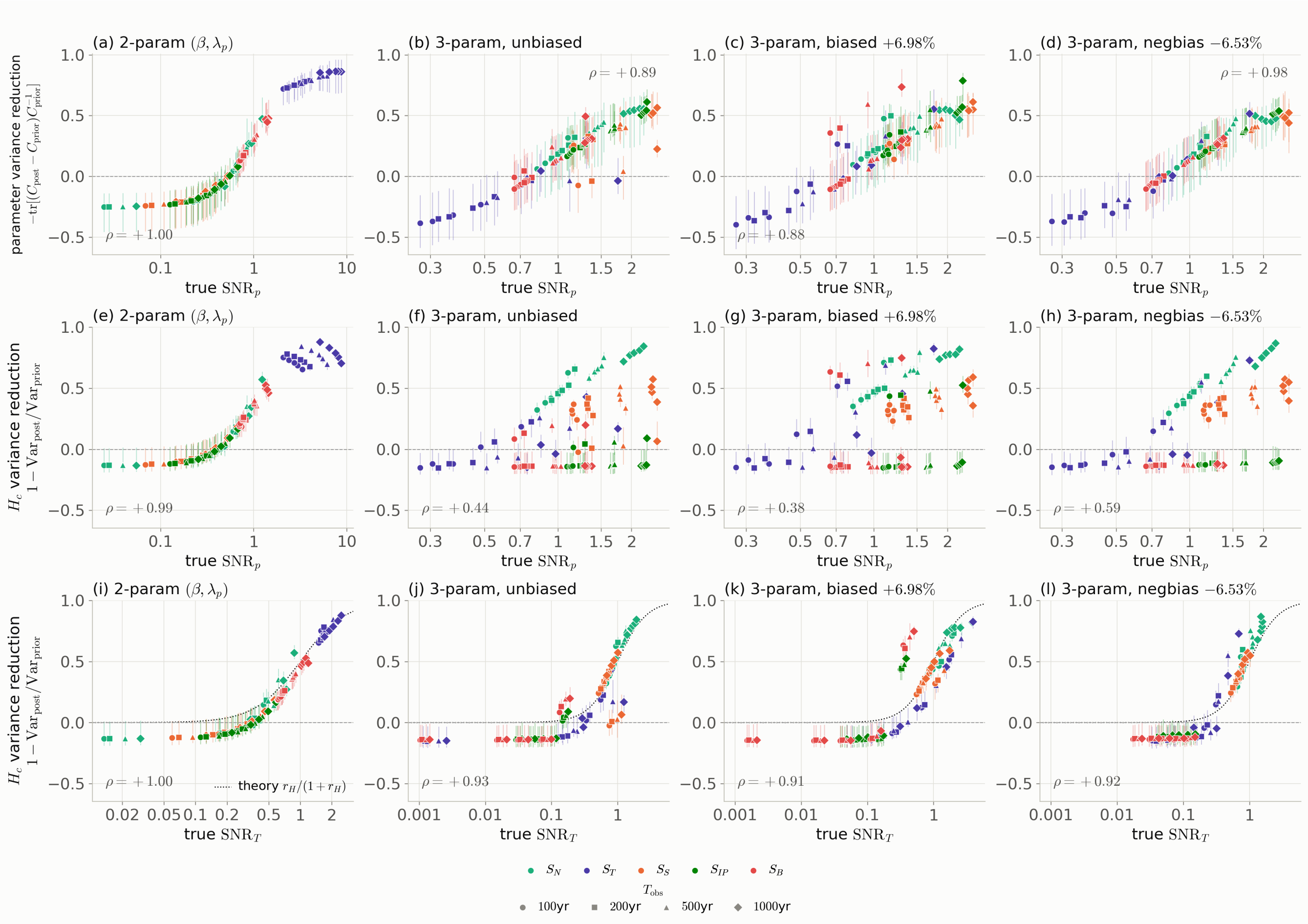

**Figure 7.** The relationship between variances of estimated critical threshold and SNR for parameter estimation or of tipping prediction. (a,e,i) 2-dimensional parameters $(\beta, \lambda_p)$ with bias, (b,f,j) 3-dimensional parameters $(\kappa_S, \eta, \kappa_{IP})$ with no bias, (c,g,k) 3-dimensional parameters $(\kappa_S, \eta, \kappa_{IP})$ with positive bias, and (d,h,l) 3-dimensional parameters $(\kappa_S, \eta, \kappa_{IP})$ with negative bias. The top row (a,b,c,d) shows the relationship between true $SNR_P$ and critical threshold estimation error, the middle row (e,f,g,h) shows the relationship between true $SNR_P$ and critical threshold estimation error, and the bottom row (i,j,k,l) shows the relationship between true $SNR_T$ and the critical threshold estimation error. The horizontal axes are $SNR_P$ in (a,b,c,d) and in (e,f,g,h) and $SNR_T$ in (I,j,k,l), while the vertical axis is critical threshold estimation error in all the panels. The light green, blue, orange, green and red scatter plots are the results with $S_N$, $S_T$, $S_S$, $S_{IP}$ and $S_B$, respectively. The circle, rectangle, triangle and rhombus show the results with 100-yr, 200-yr, 500-yr and 1000-yr periods of observation, respectively.

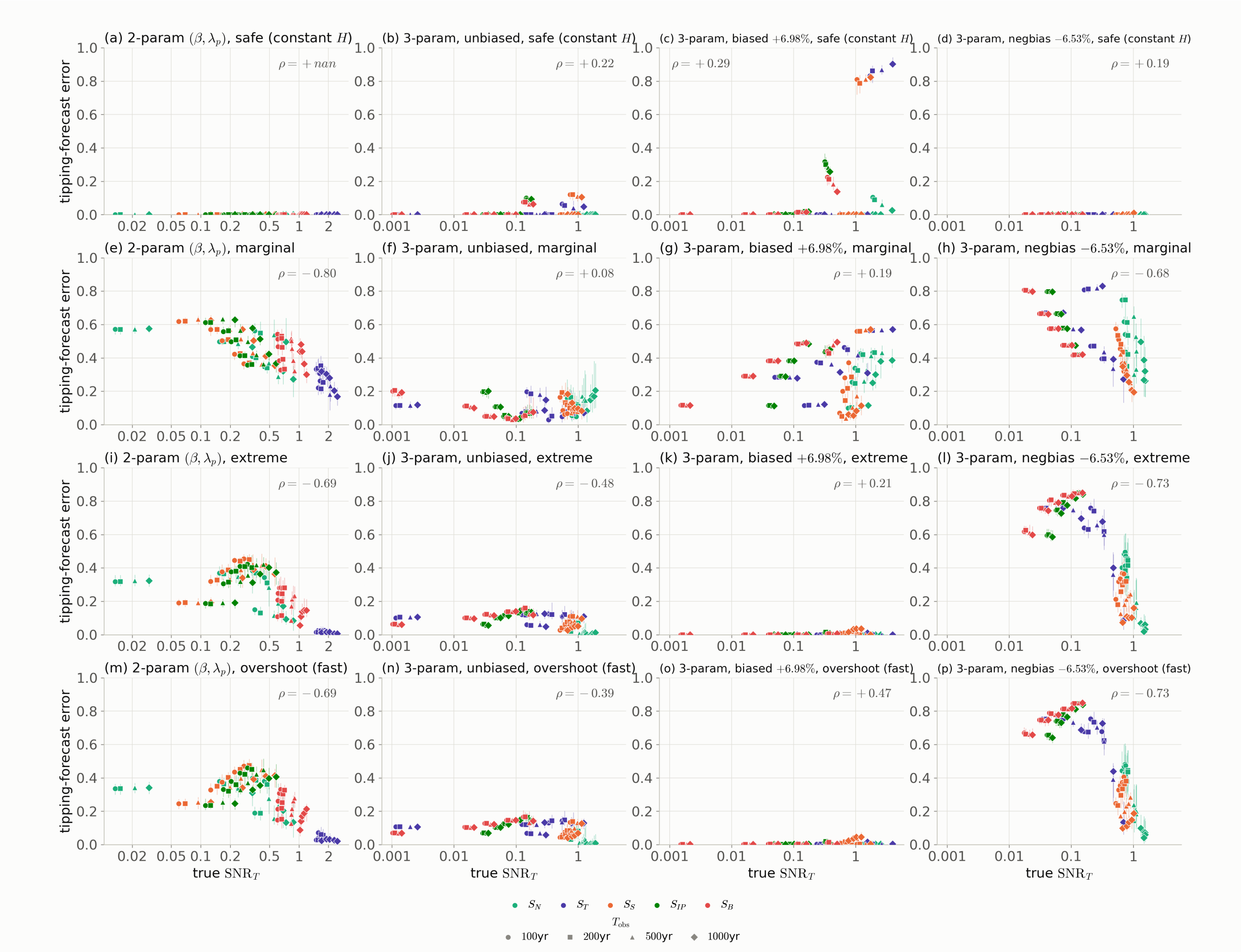

**Figure 8.** The relationship between SNR for critical threshold estimation and tipping prediction error with safe, marginal, extreme and overshooting scenarios. (a,e,i,m) 2-dimensional parameters $(\beta, \lambda_p)$ with bias, (b,f,j,n) 3-dimensional parameters $(\kappa_S, \eta, \kappa_{IP})$ with no bias, (c,g,k,o) 3-dimensional parameters $(\kappa_S, \eta, \kappa_{IP})$ with a parameter bias that increases the risk of climate tipping, and (d,h,l,p) 3-dimensional parameters $(\kappa_S, \eta, \kappa_{IP})$ with a parameter bias that decreases the risk of climate tipping. The top row (a,b,c,d) shows the results with safe scenario, the second row (e,f,g,h) shows the results with marginal scenario, the third row (i,j,k,l) shows the results with extreme scenario, and the bottom row (m,n,o,p) shows the results with overshooting scenario. The horizontal axis is $SNR_T$ while the vertical axis is tipping prediction error in all the panels. The light green, blue, orange, green and red scatter plots are the results with $S_N$, $S_T$, $S_S$, $S_{IP}$ and $S_B$, respectively. The circle, rectangle, triangle and rhombus show the results with 100-yr, 200-yr, 500-yr and 1000-yr periods of observation, respectively.

# 6 Conclusions

In this study, we defined SNRs of temporal mean statistics of linear observables for parameter estimation and predictability of climate tipping. We expected from Linear Response Theory that the temporal mean estimator should have a trade-off between increase in its sensitivity and increase in its noise. We demonstrated that both signal and noise of observables increase as the tipping point is approached especially when you select observables well aligned with the leading eigenvectors. We also demonstrated that whether the SNR increases or decreases as the system approaches a bifurcation point depends on spectral properties of Jacobian using both theoretical analysis and numerical experiments. Our analysis reveals that the SNR depends on the complex combination of its periodicity and eigenvector and there is no general trend in the SNR as the tipping point is approached. We also found that Observables that project strongly onto the leading mode tended to rank higher for AMOC tipping-threshold estimation than for model parameter estimation. We also conducted EKS experiments to evaluate the relationship between the SNR and practical predictability of climate tipping and found that the SNR for parameter estimation is a good indicator of the performance of parameter estimation, but not a good indicator of the performance of critical threshold estimation and climate tipping prediction. Then, we defined a SNR for critical threshold estimation, which is specialized for climate tipping prediction, and confirmed that the SNR for critical threshold estimation is consistent with performances of critical threshold estimation even in the case where the SNR for parameter estimation does not work as a metric of the performance of estimating the critical threshold.

We also confirmed through numerical experiments with AMOC 5-box model that the SNR for critical threshold estimation does depend highly on observable selection. We demonstrate that SNR for critical threshold estimation highly depends on the structure of the prior parameter distribution and observation selection. Crucially, a higher SNR for critical threshold estimation does not unconditionally guarantee lower tipping-forecast error when the prior mean is biased (Figure 8a–h). Because SNR for critical threshold estimation quantifies the relative reduction in posterior variance of $H_c$ rather than the removal of systematic bias, assimilating a high SNR for critical threshold estimation observable under a biased prior shrinks the ensemble around an incorrect posterior mean, producing overconfident yet biased tipping probabilities. This trade-off represents an important cautionary lesson for climate tipping prediction: maximizing SNR for critical threshold estimation strengthens statistical precision, but it can amplify forecast error if the prior parameter distribution or model structure carries substantial bias. In practice, therefore, SNR-based observation selection should be paired with bias diagnostics and prior-sensitivity checks before relying on the resulting tipping probabilities.

Our results suggest that alignment with the leading eigenmode generally contributes to a higher SNR for critical threshold estimation relative to SNR for parameter sensitivity. Previous studies designing effective observation for climate tipping prediction focuses on finding an Early Warning Signal (Scheffer et al., 2009), which is often defined with the slowest modes. For instance, in the case of AMOC, Smolders et al. (2025) and Lohmann et al. (2025) chose the observable based on the ability to detect the critical slow down. The observation capturing leading modes are crucially important, but the modes are not independent with each other and an observable with lower alignment to the leading mode can have a higher SNR for critical threshold estimation. The SNR for critical threshold estimation can be understood as projection of parameter sensitivity to the leading mode by the left eigenvector $\boldsymbol{w_c}$ at saddle-node bifurcation point. The misalignment of leading eigenvectors in observation period to those at saddle-node bifurcation point and the non-normality of the Jacobian, which renders its right eigenvectors non-orthogonal, enable the slower modes’ contribution to SNR for critical threshold estimation. Our results suggest that even when parametric uncertainty is considered, high alignment to the slowest modes is a key to detect effective observables for climate tipping prediction.

Our approach operates under the premise that parameter estimation performance is fundamentally determined by the linear sensitivity of the objective statistics to the parameter. This assumption aligns well with the practical requirements of high-dimensional parameter estimation. A prominent approach for parameter estimation and uncertainty quantification in Earth system models is Ensemble Kalman Inversion (EKI) or Ensemble Kalman Sampler (EKS) (Chen and Oliver., 2012; Emerick and Reynolds., 2013; Kovachki et al., 2019), which efficiently facilitates high-dimensional inference from complex climate data under Gaussian assumptions (Cleary et al., 2021; Wagner et al., 2025). Furthermore, although several studies have adopted Markov Chain Monte Carlo (MCMC) methods to capture non-Gaussian parameter distributions (Posselt et al., 2014; Posselt., 2016), these techniques generally necessitate a preceding calibration step or a screening process grounded of high-dimensional parameter in linear sensitivity (Cleary et al., 2021; Dunbar et al., 2021). Therefore, our implicit assumption that estimation performance is governed by the linear sensitivity of mean field within the parameter space is robust and fully consistent with established practices in practical parameter estimation.

Our study further demonstrates that the SNRs for both parameter estimation and tipping prediction can be approximated predominantly by slow-mode contributions, particularly as a tipping point is approached. Because both signals and noise are dominated by modes corresponding to small-norm eigenvalues, the SNR calculation can be streamlined by evaluating only these leading slow modes. Furthermore, we verified that an SNR estimated solely from the mean of an appropriately defined prior parameter distribution exhibits clear consistency with the actual uncertainty reduction in critical threshold estimation (Figure S5). While predictability studies for climate tipping typically incur prohibitive computational costs due to their reliance on brute-force Observing System Simulation Experiments (OSSEs) (Kubo and Sawada., 2026), these findings tentatively suggest that a prior-approximated SNR could serve as a computationally efficient surrogate for observational screening prior to executing full OSSEs. Although fully demonstrating such a pre-screening framework remains for future work, our preliminary results highlight the potential of SNR-based metrics to streamline observational design in nonlinear geophysical systems.

One of the limitations that one faces when they calculate our SNRs is approximating the spectral properties of the Jacobian. The present SNR formulation requires the Jacobian and its spectral properties, which are difficult to obtain for high-dimensional ESMs. Its application to tipping additionally requires identifying the Jacobian and characterizing its local stability. Several complementary approaches could help address these challenges. First, linear inverse modelling can estimate an effective linear evolution operator from the lagged covariance statistics of selected climate variables (Penland and Sardeshmukh., 1995). Although this operator is not generally identical to the full model Jacobian, it provides a tractable approximation of resolved relaxation and oscillation modes, which, in most cases, will dominate our SNR as we show in the subsection 2.3 if we have sufficient length of simulation data. Second, fluctuation–dissipation-based response methods can estimate the sensitivity of climate statistics, including means and second moments, from unperturbed variability, subject to assumptions about the underlying dynamics and adequate sampling (Gritsun et al., 2008; Giorgini et al., 2025). Such estimates can be validated against small-forcing ensemble experiments. Finally, extended dynamic mode decomposition provides a data-driven approximation of Koopman spectral quantities using a chosen dictionary of observables, offering a route to represent nonlinear dynamics beyond local state-space linearization (Williams et al., 2015). These Koopman modes should not, however, be identified directly with Jacobian eigenmodes, and their usefulness depends on the sampled trajectories and observable dictionary. Together, these methods offer complementary routes toward approximating the dynamical and statistical ingredients of the proposed SNR, rather than a guaranteed reconstruction of its full-system counterpart. Developing and validating such approximations could extend the framework to ESMs and help identify observables informative about approaching climate tipping.

The proposed method also requires detecting the saddles of the prior ESMs. The edge-tracking algorithms can locate invariant states on basin boundaries by iteratively refining pairs of initial conditions that evolve toward different outcomes (Skufca et al., 2006). Their application to an ocean general circulation model has demonstrated the feasibility of identifying an unstable state separating vigorous and collapsed AMOC regimes (Lohmann and Lucarini., 2024). However, an edge state need not be an equilibrium; periodic or chaotic edge states require stability analyses beyond a single equilibrium Jacobian, which incurs another limitation on the applicability of our method. Also, our method requires the ESM to approximately represent the local stability and the parameter sensitivity even before assimilation of the observation data. The mechanism causing the climate tipping should be approximately detected beforehand to apply SNRs for observation screening. The dominant source of uncertainty in AMOC tipping prediction comes from the structural error to the actual observation, so this limitation should be critical for practicality of our method.

The assumption that the observable is a linear one-dimensional observable also limits applicability of our theory to the actual system. We usually have an observation data with spatial dimensions, such as annual mean Sea Surface Salinity, which is the high-dimensional observables (Kubo and Sawada., 2026; Yarger et al., 2024; Elsaesser et al., 2025). This lets us expect that our observation data has multi-dimensions. Our framework is easily extended into multi-dimensional observable cases just changing the observation operator into a general matrix. We also can expect higher-order statistics or rare-event statistics to estimate posterior parameter to extract maximum information from available observation data (Delsole and Tippett., 2024;

Guan et al., 2026). They indicate that this theory needs to be extended into nonlinear and multi-dimensional cases to be applied to actual observation data. In addition, we assume the observation data comes from the stationary time series data, which is an infeasible assumption in the actual Earth system. Because of the rapid $CO_2$ emission increase, we only have non-stationary observation. This is a major limitation of this study and previous studies on Linear response theory when it comes to the real application. Rather than prescribing a direct recipe for full-complexity ESMs, the present framework establishes a theoretical benchmark and dynamical interpretation of how slow-mode projection, non-normality, and finite-time sampling noise jointly govern the value of observations near a bifurcation. Extending these spectral diagnostics to non-stationary forcing and high-dimensional coupled models via the surrogate approaches outlined above remains a critical next step for operational tipping-risk assessment.

# Appendix

## Appendix A.1 Derivation of the Projected Macroscopic Signal

Applying linear response theory to the deterministic steady state shift $\delta\langle \boldsymbol{x} \rangle = \epsilon J^{-1} U \boldsymbol{\delta\theta}$, the projected signal $S_{\boldsymbol{h}}$ is:

$$
\begin{aligned}
S_{\boldsymbol{h}} \coloneqq \frac{\partial \langle y \rangle}{\partial \epsilon} &= -\boldsymbol{h}^T J^{-1} U \boldsymbol{\delta\theta} \\
&= \boldsymbol{h}^T \left( \sum_{k=1}^{n} \frac{1}{-\lambda_k} \boldsymbol{v}_k \boldsymbol{w}_k^T \right) U \boldsymbol{\delta\theta} \\
&= \sum_{k=1}^{n} \frac{(\boldsymbol{h}^T \boldsymbol{v}_k)\left(\boldsymbol{w}_k^T (U \boldsymbol{\delta\theta})\right)}{-\lambda_k}.
\end{aligned}
\tag{A1}
$$

## Appendix A.2 Noise in Multidimensional Systems

To evaluate the finite-time estimation noise $N_{\boldsymbol{h}}$, the stationary covariance $K(\infty)$ is required, which we used the same notation as Santos Gutiérrez et al. (2026). The matrix $K(\infty)$ is the unique solution to the continuous Lyapunov equation:

$$
J K(\infty) + K(\infty) J^T + \sigma^2 I = 0. \tag{A2}
$$

We express $K(\infty)$ as a general tensor expansion over the right eigenvector basis: $K(\infty) = \sum_{i=1}^{n} \sum_{j=1}^{n} c_{ij} \, \boldsymbol{v}_i \boldsymbol{v}_j^T$. *then,* $c_{kq} = -\frac{\sigma^2 \boldsymbol{w}_k^T \boldsymbol{w}_q}{\lambda_k + \lambda_q}$.

*Proof.* Substituting this expansion and the spectral decomposition of $J$ into the Lyapunov equation yields:

$$
\left( \sum_{k=1}^{n} \lambda_k \, \boldsymbol{v}_k \boldsymbol{w}_k^T \right) \left( \sum_{i=1}^{n} \sum_{j=1}^{n} c_{ij} \, \boldsymbol{v}_i \boldsymbol{v}_j^T \right) + \left( \sum_{i=1}^{n} \sum_{j=1}^{n} c_{ij} \, \boldsymbol{v}_i \boldsymbol{v}_j^T \right) \left( \sum_{m=1}^{n} \lambda_m \, \boldsymbol{w}_m \boldsymbol{v}_m^T \right) + \sigma^2 I = 0. \tag{A3}
$$

Applying the biorthogonality condition $\boldsymbol{w}_k^T \boldsymbol{v}_i = \delta_{ki}$ and $\boldsymbol{v}_j^T \boldsymbol{w}_m = \delta_{jm}$, the left-hand side reduces exactly to:

$$
\sum_{i=1}^{n} \sum_{j=1}^{n} \lambda_i \, c_{ij} \boldsymbol{v}_i \boldsymbol{v}_j^T + \sum_{i=1}^{n} \sum_{j=1}^{n} \lambda_j \, c_{ij} \boldsymbol{v}_i \boldsymbol{v}_j^T = \sum_{i=1}^{n} \sum_{j=1}^{n} c_{ij} \, (\lambda_i + \lambda_j) \boldsymbol{v}_i \boldsymbol{v}_j^T = -\sigma^2 I. \tag{A4}
$$

Pre-multiplying by $\boldsymbol{w}_k^T$ and post-multiplying by $\boldsymbol{w}_q$ precisely isolates the arbitrary scalar coefficient $c_{kq}$:

$$
c_{kq} (\lambda_k + \lambda_q) = -\sigma^2 \boldsymbol{w}_k^T \boldsymbol{w}_q, \qquad c_{kq} = -\frac{\sigma^2 \boldsymbol{w}_k^T \boldsymbol{w}_q}{\lambda_k + \lambda_q}. \tag{A5}
$$

## Appendix A.3 Exact Variance of Discrete-Time Averaging (Multidimensional Case)

We derive an analytical expression for the variance of the discrete-time average, extending the one-dimensional derivation to the multidimensional case.

$$
\begin{gathered}
\mathrm{Var}(\hat{y}_T) = \frac{1}{N^2} \sum_{i=1}^{N} \sum_{j=1}^{N} \boldsymbol{h}^T C(|i-j|\Delta t) \boldsymbol{h} \\
= \frac{1}{N^2} \sum_{i=1}^{N} \sum_{j=1}^{N} \sum_{k=1}^{n} \sum_{q=1}^{n} c_{kq} \, e^{-\lambda_k |i-j| \Delta t} (\boldsymbol{h}^T \boldsymbol{v}_k)(\boldsymbol{v}_q^T \boldsymbol{h}) \\
= \frac{1}{N^2} \sum_{k=1}^{n} \sum_{q=1}^{n} c_{kq} \, (\boldsymbol{h}^T \boldsymbol{v}_k)(\boldsymbol{h}^T \boldsymbol{v}_q) I_k,
\end{gathered}
\tag{A6}
$$

where

$$
\begin{gathered}
I_k := \sum_{i=1}^{N} \sum_{j=1}^{N} e^{-\lambda_k |i-j| \Delta t} = N \frac{1+\alpha_k}{1-\alpha_k} - 2\alpha_k \frac{1-\alpha_k^N}{(1-\alpha_k)^2}, \\
\alpha_k := e^{-\lambda_k \Delta t}, \qquad c_{kq} := -\frac{\sigma^2 \boldsymbol{w}_k^T \boldsymbol{w}_q}{\lambda_k + \lambda_q}.
\end{gathered}
\tag{A7}
$$

Refer to Appendix A.2 to see the derivation of $c_{kq}$.

## Appendix A.4

Assuming that $\varepsilon := \max\limits_{j \in \{k+1, k+2, \ldots, n\}} \left| Re\left( \frac{-\lambda_1}{-\lambda_j} \right) \right|$. The signal is transformed into the following equation:

$$
\sum_{i=1}^{n} \frac{(\boldsymbol{h}^T \boldsymbol{v}_i)\left(\boldsymbol{w}_i^T (U \cdot \mathbb{I})\right)}{-\lambda_i} = \sum_{i=1}^{k} \frac{(\boldsymbol{h}^T \boldsymbol{v}_i)\left(\boldsymbol{w}_i^T (U \cdot \mathbb{I})\right)}{-\lambda_i} + \sum_{j=\mathrm{k}+1}^{n} \frac{(\boldsymbol{h}^T \boldsymbol{v}_j)\left(\boldsymbol{w}_j^T (U \cdot \mathbb{I})\right)}{-\lambda_1} \frac{-\lambda_1}{-\lambda_j},
\tag{A8}
$$

Then, the absolute value of the second term in the right-hand sides satisfies the following:

$$
\left| \sum_{j=\mathrm{k}+1}^{n} \frac{(\boldsymbol{h}^T \boldsymbol{v}_j)\left(\boldsymbol{w}_j^T (U \cdot \mathbb{I})\right)}{-\lambda_1} \frac{-\lambda_1}{-\lambda_j} \right| \leq \sum_{j=\mathrm{k}+1}^{n} \left| Re\left( \frac{(\boldsymbol{h}^T \boldsymbol{v}_j)\left(\boldsymbol{w}_j^T (U \cdot \mathbb{I})\right)}{-\lambda_1} \right) \right| \cdot \left| Re\left( \frac{-\lambda_1}{-\lambda_j} \right) \right| = O(\varepsilon).
\tag{A9}
$$

We did the same approximation to the noise part:

$$
\sum_{k=1}^{n} \sum_{q=1}^{n} c_{kq} \, (\boldsymbol{h}^T \boldsymbol{v}_k)(\boldsymbol{h}^T \boldsymbol{v}_q) = \sum_{i=1}^{k} \sum_{j=1}^{k} c_{ij} \, (\boldsymbol{h}^T \boldsymbol{v}_i)(\boldsymbol{h}^T \boldsymbol{v}_j) + \sum_{(i,j) \notin \{1,2,\ldots,k\} \times \{1,2,\ldots,k\}} -\frac{\sigma^2 \boldsymbol{w}_k^T \boldsymbol{w}_q}{\lambda_1 + \overline{\lambda_1}} (\boldsymbol{h}^T \boldsymbol{v}_i)(\boldsymbol{h}^T \boldsymbol{v}_j) \frac{-(\lambda_1 + \overline{\lambda_1})}{-(\lambda_k + \lambda_q)},
\tag{A10}
$$

then,

$$\left|\sum_{(i,j)\notin\{1,2,\ldots,k\}\times\{1,2,\ldots,k\}} -\frac{\sigma^2 \boldsymbol{w}_k^T \boldsymbol{w}_q}{\lambda_1+\overline{\lambda_1}}(\boldsymbol{h}^T\boldsymbol{v}_i)(\boldsymbol{h}^T\boldsymbol{v}_j)\frac{-(\lambda_1+\overline{\lambda_1})}{-(\lambda_k+\lambda_q)}\right|$$

$$\leq \sum_{(i,j)\notin\{1,2,\ldots,k\}\times\{1,2,\ldots,k\}} \left|Re\left(-\frac{\sigma^2 \boldsymbol{w}_k^T \boldsymbol{w}_q}{\lambda_1+\overline{\lambda_1}}(\boldsymbol{h}^T\boldsymbol{v}_i)(\boldsymbol{h}^T\boldsymbol{v}_j)\right)\right| \cdot \left|Re\left(\frac{-(\lambda_1+\overline{\lambda_1})}{-(\lambda_k+\lambda_q)}\right)\right| = O(\varepsilon). \tag{A11}$$

## Appendix A.5 Damped Newton method for detecting fold points and approximating their eigenvectors and sensitivity matrix at the fold

The fold point $(x_{c,}H_c)$ and its associated right null vector $(v_c)$ were computed by applying a damped Newton method to the nine-dimensional augmented system $F(x,H;\theta)|_{H=H_c}=0$, $J(x,H;\theta)|_{H=H_c}v=0$, and $v^Tv=1$, with unknowns $y=(x,H_c,v)\in\mathbb{R}^9$, where $J$ is the Jacobian. At each iteration, $J$ was recomputed at the current iterate using centered finite differences with step sizes of $10^{-5}$ to $10^{-6}$. Since $F$ is quadratic in $x$ within regions where the relevant signs remain unchanged, these differences have zero truncation error in exact arithmetic, provided that the difference stencil remains within the same region. The Jacobian of the augmented system was assembled semi-analytically, with $\frac{\partial(Av)}{\partial x}$ evaluated by centered finite differences of $A$, holding $v$ fixed. Newton updates were damped so that the accepted increments satisfied $|\Delta H|\leq 0.025$ and $\|\Delta x\|_\infty\leq 0.005$. Convergence was declared when the infinity norm of the augmented residual fell below $10^{-14}$ for the true-parameter case and $10^{-12}$ for the other parameter settings.

## Appendix A.6 Update scheme of the EKS algorithm

The ensemble is updated with the ALDI sampler of Garbuno-Iñigo et al. (2020), the affine-invariant, finite-sample-corrected variant of the original Ensemble Kalman Sampler as implemented by the package’s Sampler process (option sampler_type="aldi"). Given the current ensemble $\{\varphi^{(j)}\}_{j=1}^{n_{\text{ens}}}$ (rows of a matrix $\Phi_{\text{ens}}\in\mathbb{R}^{n_{\text{ens}}\times 2}$) and its forward-map evaluations $\{g^{(j)}=\mathcal{G}(\theta^{(j)})\}_{j=1}^{n_{\text{ens}}}$, one ALDI step computes the ensemble mean $\bar{\varphi}$ and anomalies $U=\Phi_{\text{ens}}-\bar{\varphi}\mathbf{1}^T$, the empirical ensemble covariance $\hat{C}=\frac{1}{n_{\text{ens}}}U^TU$ (diagonally regularized), the forward-map anomalies $E=G_{\text{ens}}-\bar{g}\mathbf{1}^T$ and misfits $R=G_{\text{ens}}-y\mathbf{1}^T$, and the $n_{\text{ens}}\times n_{\text{ens}}$ matrix

$$D=\frac{1}{n_{\text{ens}}}\,E^T\Gamma^{-1}R, \tag{A12}$$

and then applies the semi-implicit Euler–Maruyama step

$$\begin{aligned}\Phi_{\text{ens}}^{\text{new}} \;=\;& [I+\Delta t\,(C_0^{-1}\hat{C})^T]^{-1}\left[\Phi_{\text{ens}}-\Delta t\,UD+\Delta t\,\hat{C}\,C_0^{-1}\varphi_0\mathbf{1}^T+\Delta t\;d_\varphi+1/n_{\text{ens}}\,U\right]\\ &+\sqrt{2\Delta t}\;(1/\sqrt{n_{\text{ens}}}\,U)^T\Xi,\end{aligned} \tag{A13}$$

where $d_\varphi = 2$ is the parameter dimension and $\Xi$ is an $n_{\text{ens}} \times n_{\text{ens}}$ matrix of i.i.d. standard Gaussian noise (ensemble-square-root sampling noise). Equation (A13) discretizes the ensemble-covariance-preconditioned Langevin SDE $d\varphi = -\hat{C}\,\nabla\Phi(\varphi)\,dt + \sqrt{2\hat{C}}\,dW$, whose stationary measure is exactly $\pi(\varphi \mid y) \propto e^{-\Phi(\varphi)}$ in the mean-field (large-ensemble, Gaussian) limit; the term $\Delta t\,\frac{d_\varphi+1}{n_{\text{ens}}}U$ is the ALDI finite-sample correction that removes a systematic bias present in the original (non-affine-invariant) EKS update at finite $n_{\text{ens}}$.

The step size $\Delta t$ is *not* fixed: it is recomputed every iteration by the package’s default scheduler for Sampler processes, EKSStableScheduler(1.0, eps()),

$$\Delta t_{\text{it}} = \frac{1}{\|D_{\text{it}}\| + \varepsilon}, \tag{A14}$$

using the same $D$ matrix defined above but evaluated on the current iteration’s ensemble, so that steps automatically shrink when the misfit gradient is large and grow as the ensemble approaches the posterior mode.

## Acknowledgement

We used the AI, Claude Sonnet 5 and Opus 5.5 and Gemini 3.1 pro, while the theory, coding, generating figures and writing the manuscript. Part of the equation transformation, especially Appendix A.2 and A.3, is realized by AI, followed by rigorous review by the authors. The AMOC 5-box model and its coupling to EKS is also with great contribution of AI referring to Wood et al., 2019 and documents in Software package EnsembleKalmanProcesses.jl by Dunbar et al., 2022. All conceptualization, experimental design, and algorithm design were conducted solely by the authors. All AI-assisted derivations, code, and text were thoroughly verified and reviewed by the authors, who take full responsibility for the integrity and accuracy of the manuscript. AK was supported by the Recommendation Program for Young Researchers and Woman Researchers, and the Self-directed Research and Activity Funding for Fiscal Year 2025. AK and YS also partially supported by JSPS KAKENHI (Grant Number 26K00012) and JST Moonshot R&D project (JMPJMS2281). Furthermore, AK receives financial support provided by the International Graduate Program of Innovation for Intelligent World, and the JST Support for Pioneering Research Initiated by the Next Generation (SPRING), Project for Fostering Advanced Human Resources to Lead Green Transformation (SPRING GX).

## Author contribution

AK led the conceptualization and methodology development, carried out the theoretical analysis, implemented the model and analysis code, performed the numerical experiments, prepared the figures, and wrote the original draft. MSG contributed to the conceptualization and revised the manuscript. OD contributed to the conceptualization. YS supervised the research and revised the manuscript.

## Code and data availability

The ensemble Kalman sampling experiments used the open-source Julia package EnsembleKalmanProcesses.jl (Dunbar et al., 2022). All data analyzed in this study were generated in the numerical experiments, including the synthetic observations used in the observing system simulation experiments.

**Text S1**.

We introduced a simple coupled model with atmospheric and oceanic components. The new model, AMOC 5-box coupled with Lorenz63 model, is a multi-scale system to demonstrate that the SNRs defined in the main manuscript can be approximated only by the slow mode contribution. The ocean component is the same as the model used in the main manuscript except for the forcing parameter. Instead of $H$, we used $H_{eff}$ defined in the following paragraphs. We describe the atmospheric model and how we couple the model to the ocean component.

$$\frac{dx}{dt} = \frac{\sigma_{63}(y - x)}{\tau},$$

$$\frac{dy}{dt} = \frac{x(\rho_{eff} - z) - y}{\tau},$$

$$\frac{dz}{dt} = \frac{xy - bz}{\tau},$$

where $x, y, z$ are atmospheric variables and parameters are defined as the following, $\sigma_{63} = 10, b = \frac{8}{3}$. $\tau$ is time scale of this system selected from $\{1yr,\ 10yr\}$. In this experiment the gap of the timescale of the two components is critical to confirm that the SNRs can be approximated only by the slow modes, so we enabled controlling the time scale of the atmospheric model.

The atmosphere and ocean modes are coupled through the following equations:

$$H_{eff} = H - c_{ao} \frac{|x| - x_{ref}}{x_{ref}},$$

$$\rho_{eff} = \rho_0 \left(1 + c_{oa} \frac{q - q_{ref}}{q_{ref}}\right),$$

where $c_{ao} = 1.0$, $c_{oa} = 0.031$, $q_{ref} = 17.267$, $x_{ref} = 4.8306$. We also added the noise process as the following equations:

$$dX = f(X, H)\, dt + \Sigma\, dW_X, \qquad X = (S_N, S_T, S_S, S_{IP}, x, y, z),$$

$$\Sigma = diag\left(10^{-6}, 10^{-6}, 10^{-6}, 10^{-6}, \frac{1}{\sqrt{\tau}}, \frac{1}{\sqrt{\tau}}, \frac{1}{\sqrt{\tau}}\right).$$

This model is used to obtain Figure S1, which demonstrates that the SNRs are approximated only by the contribution from ocean components.

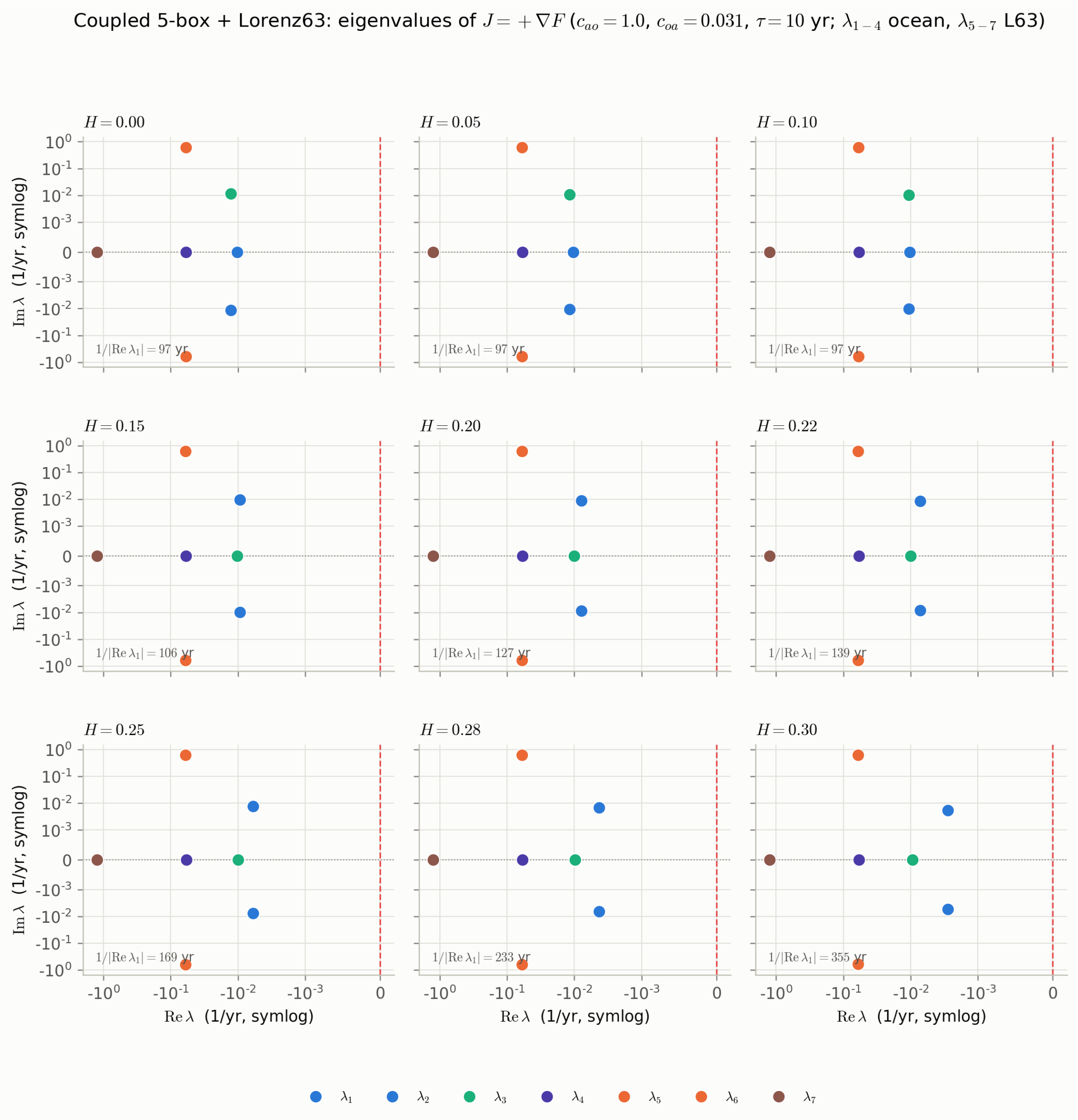

**Figure S1.** The seven eigenvalues of the five-box Jacobian $J = \nabla F$ in the complex plane at the six hosing values with $\tau = 10yr$. The colours distinguish the eigenvalue index $\lambda_1, \ldots, \lambda_7$, and the red dashed line marks the bifurcation point $\mathrm{Re}\,\lambda = 0$.

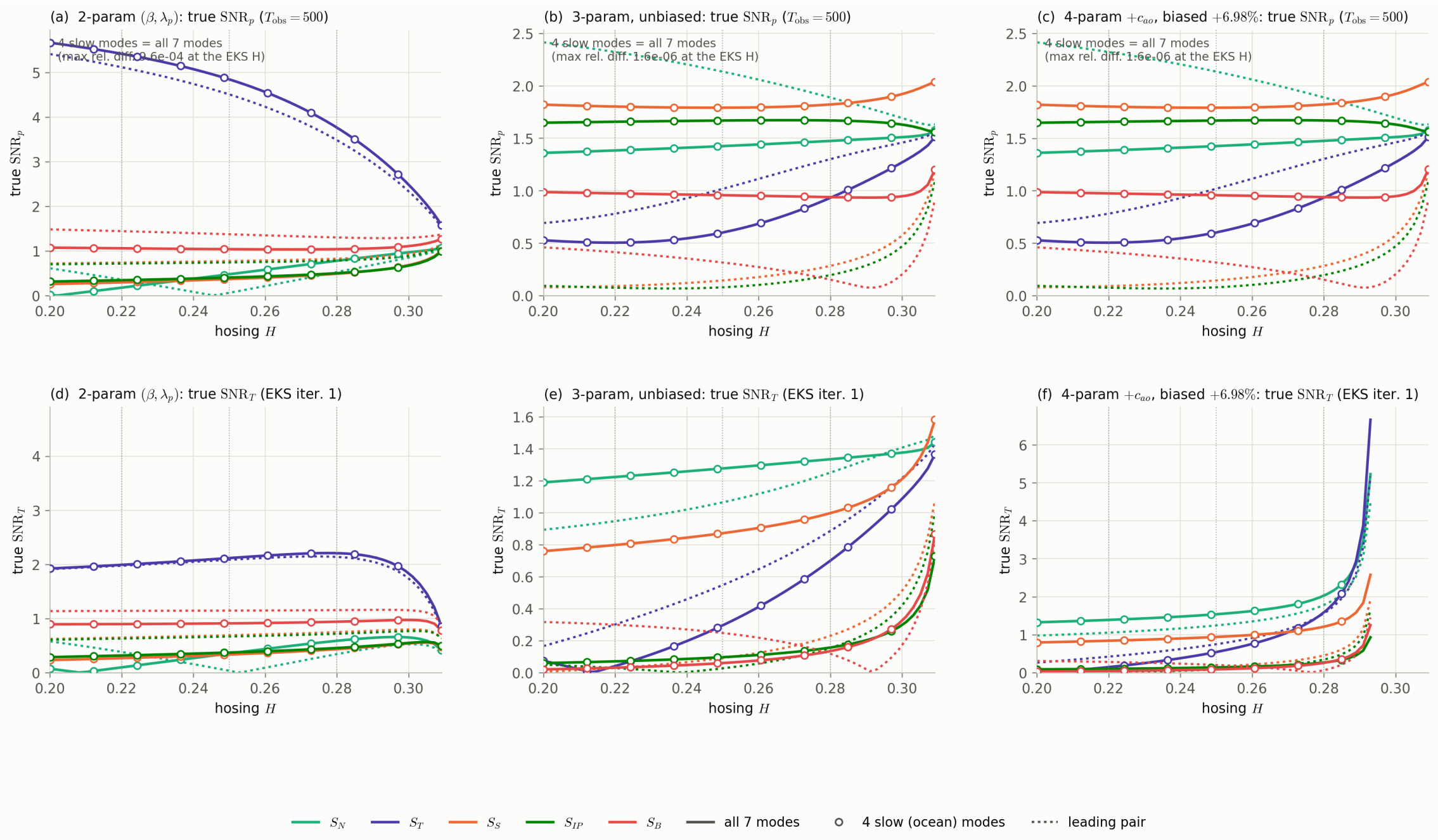

**Figure S2.** The SNRs for parameter estimation and critical threshold estimation with 2-dimensional, 3-dimensional, and 4-dimensional unknown parameters when $\tau = 10yr$. (a,b,c) The SNRs of parameter estimation, (d,e,f) The SNRs for tipping prediction. (a,d) 2-dimensional unknown parameter $(\beta, \lambda_p)$, (b,e) 3-dimensional unknown parameter $(\kappa_S, \eta, \kappa_{IP})$, (c,f) 4-dimensional unknown parameter $(\kappa_S, \eta, \kappa_{IP}, c_{ao})$. Solid lines are SNRs to be targeted, dashed lines are sum of contributions from leading pair of modes, and lines with white dots are sum of contributions from top 4 slowest modes, respectively. Even though the decay rate of $4^{th}$ slowest modes and $5^{th}$ and $6^{th}$ slowest modes are almost the same, the SNRs are well approximated only with the leading 4 modes.

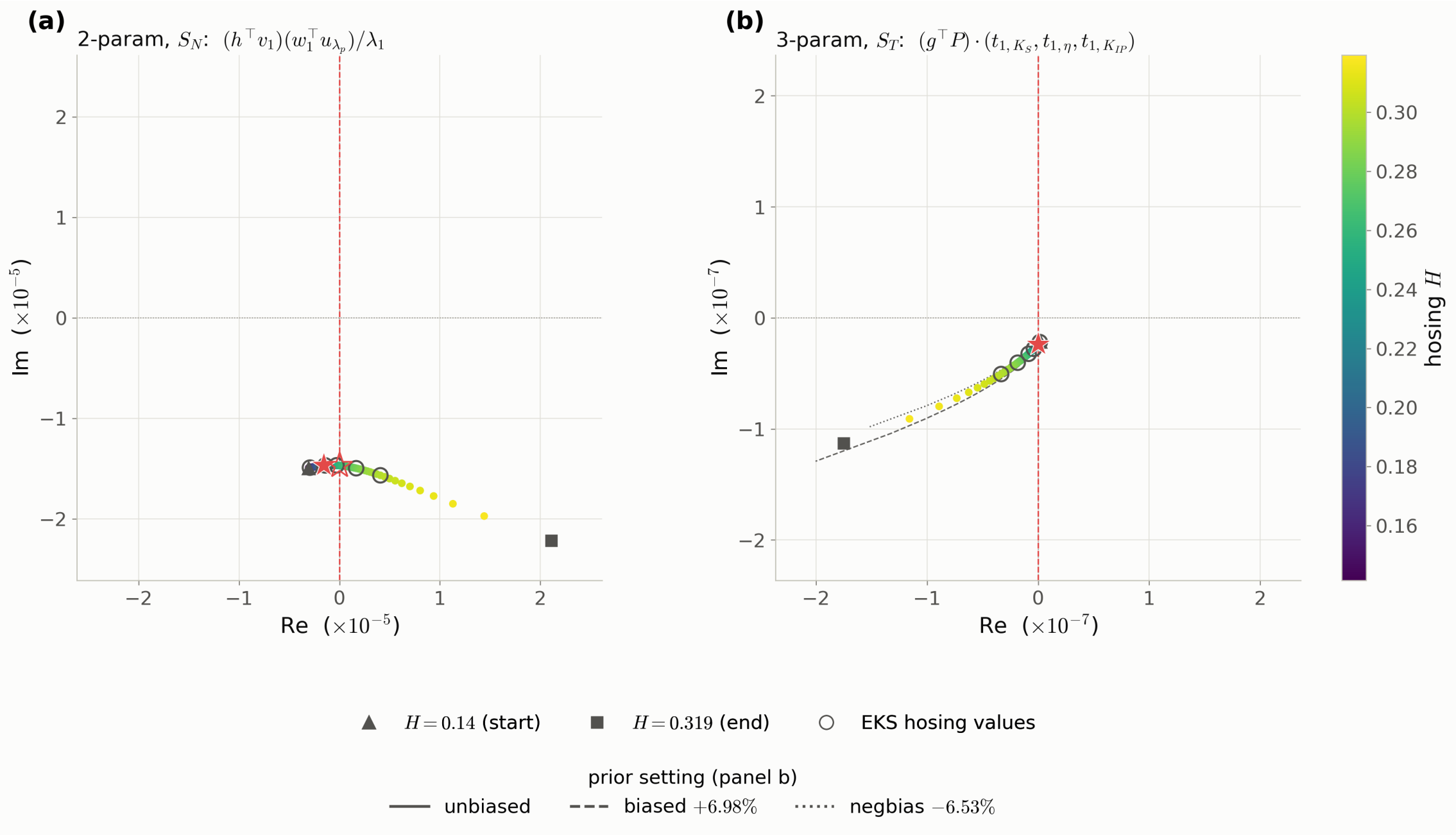

**Figure S3.** Signal annihilation of (a) $S_N$, in 2 unknown parameter cases, and (b) $S_T$ in 3 unknown parameter cases. We plotted signal contributed by the first eigenvalues and eigenvectors in complex plain. Color shows the value at different forcing parameter. The red star shows the point where the SNR takes local minimum value at around $H = 0.22$. We observed the value crossing imaginary axis.

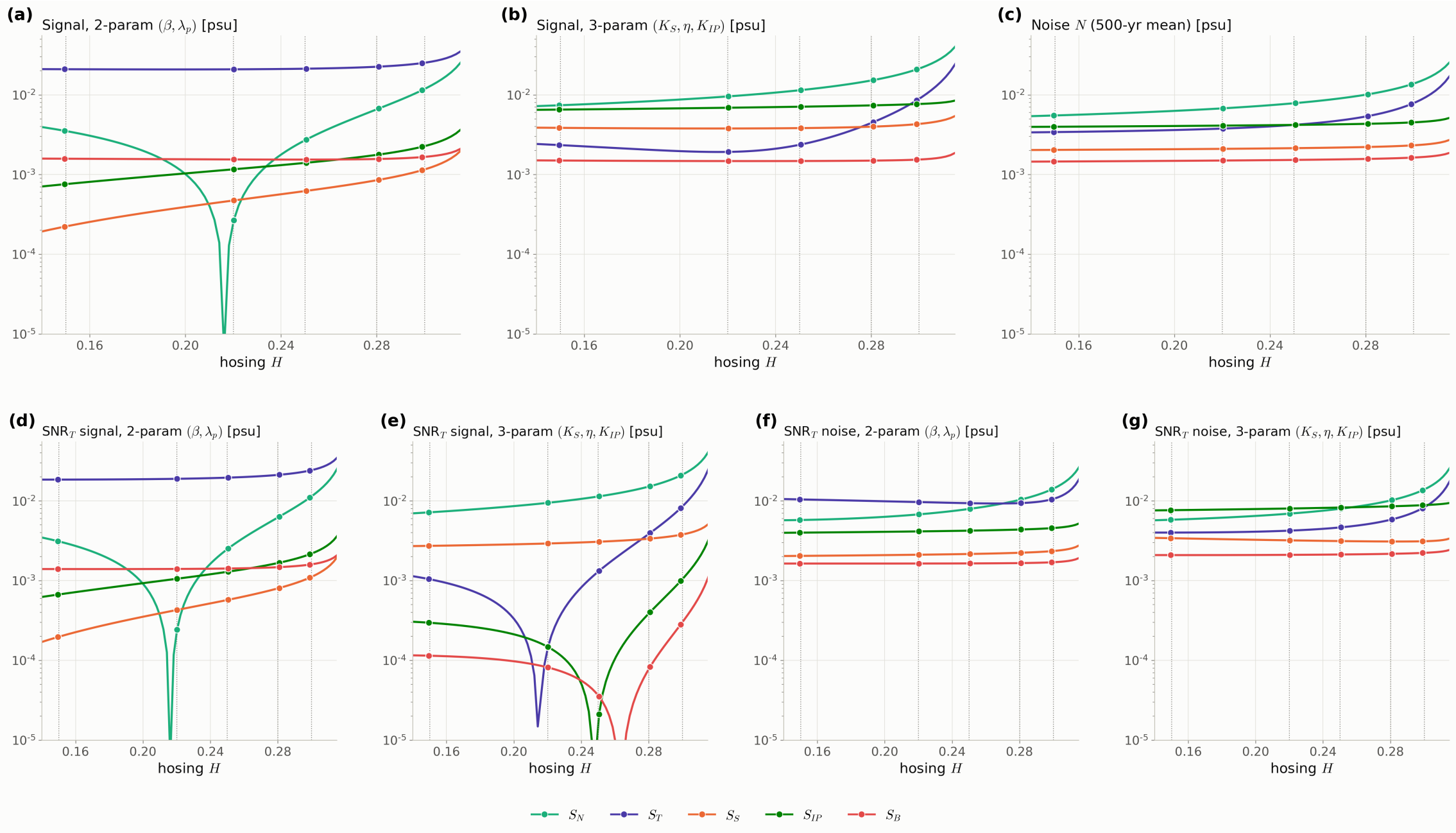

**Figure S4.** Signal and noise with difference observables and forcing parameter. (a-c) Components of SNR for parameter estimation. (a) Signal in the case with 2 unknown parameters, (b) Signal in the case with 3 unknown parameters, (c)Noise. Signal of SNR for parameter estimation is defined as $\sqrt{\boldsymbol{s_h}^T C_{prior} \boldsymbol{s_h}}$, and noise of SNR for parameter estimation is defined as $\sqrt{V_{\boldsymbol{h}}}$ in Eq. 10. (d-g) Components of SNR for critical threshold estimation. (d) Signal in the case with 2 unknow parameters, (e) Signal in the case with 3 unknown parameters, (f) Noise in the case with 2 unknown parameters, (g) Noise in the case with 3 unknown parameters. Signal of SNR for critical threshold estimation is defined as $\left|\boldsymbol{g}^T C_{prior} \boldsymbol{s_h}\right|$, and noise of SNR for critical threshold estimation is defined as $\sqrt{\left(\boldsymbol{g}^T C_{prior} \boldsymbol{g}\right)\left(\boldsymbol{s_h}^T C_{prior} s_{\boldsymbol{h}} + V_{\boldsymbol{h}}\right) - \left(\boldsymbol{g}^T C_{prior} \boldsymbol{s_h}\right)^2}$. Blue, light green, orange, green and red lines show the results with $S_T$, $S_N$, $S_S$, $S_{IP}$ and $S_b$, respectively. Observation period is fixed to 500 years.

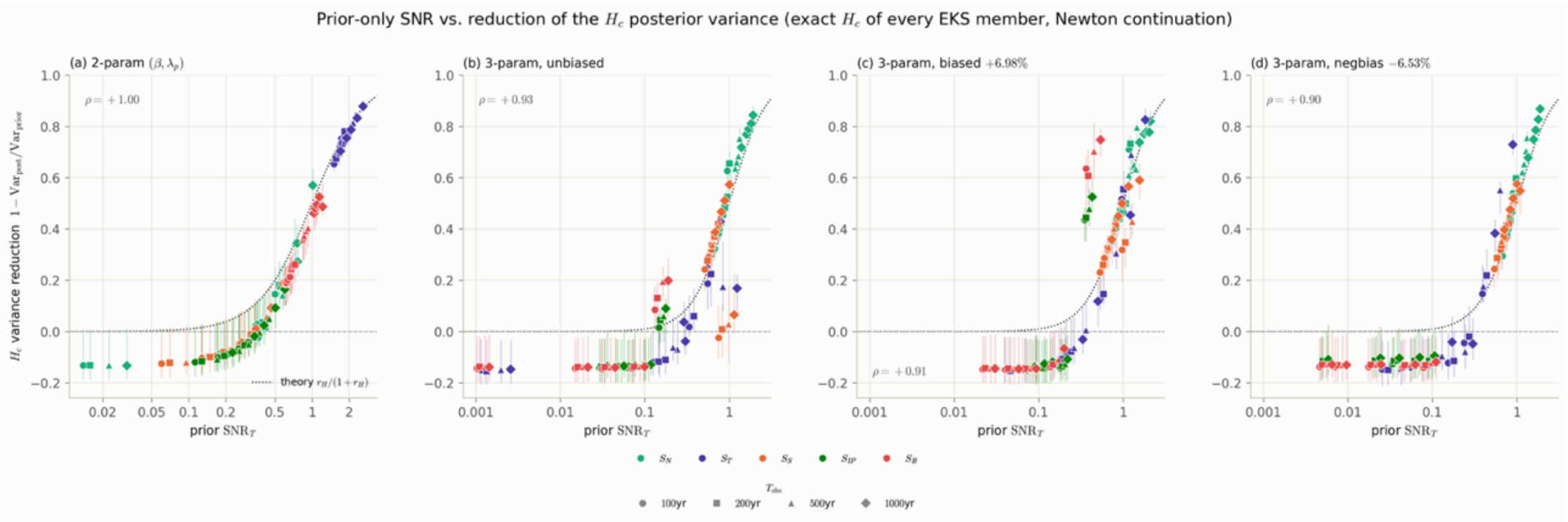

**Figure S5.** The relationship between the prior-approximated SNR for critical threshold estimation error. (a) 2-dimensional parameters $(\beta, \lambda_p)$ with bias, (b) 3-dimensional parameters $(\kappa_S, \eta, \kappa_{IP})$ with no bias, (c) 3-dimensional parameters $(\kappa_S, \eta, \kappa_{IP})$ with positive bias, and (d) 3-dimensional parameters $(\kappa_S, \eta, \kappa_{IP})$ with negative bias. The horizontal axis is prior-approximated $SNR_T$, while the vertical axis is critical threshold estimation error. The light green, blue, orange, green and red scatter plots are the results with $S_N$, $S_T$, $S_S$, $S_{IP}$ and $S_B$, respectively. The circle, rectangle, triangle and rhombus show the results with 100-yr, 200-yr, 500-yr and 1000-yr periods of observation, respectively.